\documentclass[amsmath,amssymb,aps,prd,twocolumn,superscriptaddress,nofootinbib]{revtex4-2}

\usepackage{graphicx}
\usepackage{dcolumn}
\usepackage{bm}
\usepackage{hyperref}
\usepackage{physics}
\usepackage{amsfonts}
\usepackage{xcolor}
\usepackage[normalem]{ulem}
\hypersetup{hidelinks}

\begin{document}

\title{An information geometric approach to the eigenstate thermalization hypothesis}

\author{Jin Mo Bok}
\email[Jin Mo Bok: ]{jinmobok@postech.ac.kr}
\affiliation{Department of Physics, POSTECH, Pohang, Gyeongbuk 37673, Korea}

\author{Ki-Seok Kim}
\email[Ki-Seok Kim: ]{tkfkd@postech.ac.kr}
\affiliation{Department of Physics, POSTECH, Pohang, Gyeongbuk 37673, Korea}
\affiliation{Asia Pacific Center for Theoretical Physics (APCTP), Pohang, Gyeongbuk 37673, Korea}

\author{Arpita Mitra}
\email[Arpita Mitra: ]{arpita.mit@mahidol.ac.th}
\affiliation{Centre for Theoretical Physics \& Natural Philosophy, Mahidol University, Nakhonsawan 60130, Thailand}

\author{Debangshu Mukherjee}
\email[Debangshu Mukherjee: ]{debangshum@postech.ac.kr} 
\affiliation{Department of Physics, POSTECH, Pohang, Gyeongbuk 37673, Korea}

\begin{abstract}
This paper presents an information-geometric framework for the eigenstate thermalization hypothesis (ETH) that connects the Functional Renormalization Group (FRG) flow in the coupling-parameter space \(\mathcal{M}_{\text{param}}\) to the quantum geometry of eigenstates. First, we show that both the FRG flow and Dyson's Brownian motion on the spectral manifold \(\mathcal{N}_{\text{eigen}}\) admit dual descriptions in terms of Perelman's modified Ricci flow. Specifically, for a family of initial eigenvalue distributions, we derive the scalar potential \(\Phi _{0}\) from the Dyson probability current and prove that it satisfies Perelman's stationary metric and scalar equations at a spectral fixed point. To project this spectral correspondence directly onto the quantum eigenstates, we construct a coordinate map between \(\mathcal{M}_{\text{param}}\) and the two-dimensional Fubini–Study state manifold \(\mathcal{N}_{\text{state}}\) by equalizing their scalar curvatures under Weyl scaling and solving the resulting Monge–Ampère-type partial differential equations. In the chaotic regime, the generalized Ricci flow converges to a shrinking gradient Ricci soliton, driving nonintegrable spectra toward random matrix universality. However, because high-energy level repulsion crosses over to Poisson statistics in the low-energy sector near the Wilson–Fisher fixed point, this metric mapping alone does not guarantee that the probability densities agree across all energy scales. In the chaotic regime \(\Lambda\geq\Lambda_{\mathrm{ETH}}\), we account for this scale dependence by deriving a finite geometric upper bound on the squared Wasserstein distance \(W_{2}^{2}\) between the field-theoretic and invariant random matrix measures. On the uniformized real projective plane \(\mathbb{RP}^{2}\), we sharpen this bound using the relative entropy \(D_{\mathrm{KL}}\) between the two measures, where the scalar curvature \(K\) and the minimum conformal exponent \(\sigma _{\min }\) set a geometric prefactor that can diverge near integrability.
\end{abstract}

\maketitle

\section{Introduction}

The Eigenstate Thermalization Hypothesis (ETH) parameterizes the matrix elements of local operators in the energy eigenbasis of isolated quantum many-body systems via the microcanonical ensemble and the thermodynamic entropy \cite{deutsch1991,srednicki1994,d22016quantum,Srednicki1999,Cipolloni2021}. Diagnostics of ETH include numerical exact diagonalization \cite{rigol2008thermalization,SantosRigol2010} and algebraic derivations for specific models such as the Sachdev-Ye-Kitaev (SYK) model \cite{maldacena2016standard,Nayak2019}. However, conventional algebraic derivations remain model-dependent, and numerical diagnostics face limitations due to the exponential growth of the Hilbert space. A model-independent principle governing the relaxation toward the thermodynamic ensemble in generic non-integrable systems has not been fully established, because a coordinate-free framework connecting field-theoretic parameter deformations directly to the geometry of quantum eigenstates is missing. This paper presents a coordinate-free derivation for non-integrable systems from an information-geometric perspective.

We formalize this derivation by constructing an information-geometric mapping between the Functional Renormalization Group (FRG) flow of coupling constants in a two-dimensional parameter space $\mathcal{M}_{\text{param}}(r, u)$ of a real scalar field theory—coordinated by the bare mass squared $r$ and the quartic interaction coupling $u$ \cite{wetterich1993exact,Berges2002}—and the Fubini-Study metric defined on a two-dimensional target state manifold $\mathcal{N}_{\text{state}}(x, y)$ of a random matrix ensemble governed by the Gaussian Orthogonal Ensemble (GOE) \cite{Berry2020}. Under this framework, the FRG flow is represented as a dual realization of Perelman's modified Ricci flow \cite{perelman2002,BokKim2026}.

The geometric link originates from the evolution of the probability density functional governing the coupling parameters. When the FRG flow is cast into a Polchinski-type functional differential equation, the deformation of the probability density satisfies a generalized Fokker-Planck equation \cite{polchinski1984renormalization}. Within this transport framework, the renormalization scale acts as the monotonic flow time in the $(r, u)$ parameter space, mapping continuously to the internal deformation coordinates of the target state space. The underlying drift force is determined by the gradient of an information potential derived from the statistical effective action landscape. From this evolving probability distribution, one defines the Fisher information metric $g_{ab}(r, u)$ on the parameter space \cite{amari2016}. The time evolution of the Fisher information metric under the Fokker-Planck dynamics yields a geometric deformation equation \cite{BokKim2026}, where the time derivative of the Fisher metric generates terms proportional to the Hessian of the information potential.

At the macroscopic level, this renormalization group evolution exhibits a duality with Perelman's modified Ricci flow equation incorporating a background dilaton field $\psi_{\text{param}}(r, u)$ \cite{perelman2002,BokKim2026}. In this geometric representation, the Ricci curvature tensor captures the intrinsic statistical correlations within the $\phi ^{4}$ parameter space, while the Hessian term—arising from the diffeomorphism invariance associated with $\psi _{\text{param}}$—governs the drift toward macroscopic equilibrium.

Building on this duality, the present paper investigates the ETH by comparing the field-theoretic measure near the Wilson--Fisher fixed point with the Gaussian Orthogonal Ensemble (GOE) reference measure. To establish a direct correspondence on the spectral side, we derive a scalar potential $\Phi_{0}$ from the initial Dyson probability current that serves as the spectral counterpart to the FRG dilaton $\psi _{\text{param}}$. At a spectral fixed point where the Dyson metric evolution matches modified Ricci flow, $\Phi_{0}$ satisfies Perelman's stationary metric and scalar equations, placing both the field-theoretic and spectral flows on equal geometric footing.

However, because the ETH is fundamentally a statement about energy eigenstates rather than eigenvalues alone, this spectral correspondence must be lifted to the geometry of eigenstates. Eigenvalue spacings directly control how sensitive an eigenstate is to perturbations in the Hamiltonian parameters. In the GOE, linear level repulsion ($\beta=1$) suppresses small energy gaps, while rare near-degeneracies produce an inverse-square tail in the distribution of the quantum metric trace~\cite{Berry2020}. For the real eigenstates considered here, the Berry curvature vanishes, leaving the real, symmetric Fubini--Study metric $G_{ij}(x,y)$ to measure how far an eigenstate moves as parameters vary~\cite{Provost1980, Venuti2007}. This Fubini--Study metric thus provides the natural target geometry for mapping the field-theory parameter space onto the quantum state manifold.

With both the field-theoretic parameter space and the random-matrix state manifold equipped with their respective two-dimensional Riemannian structures, the geometric mapping between them is evaluated directly via a smooth coordinate pullback $g_{ab} = J^i_{\ a} J^j_{\ b} G_{ij}$ mediated by the coordinate Jacobian matrix $J^i_{\ a} \equiv \partial x^i / \partial \theta^a$. To match the distinct underlying metric structures, we use Weyl scaling to equalize the rescaled scalar curvatures at corresponding points, $\bar{R}_g = \bar{R}_G \equiv K$, with $K$ a positive constant at the shrinking soliton fixed point. This curvature equalization condition yields a system of nonlinear partial differential equations (PDEs) for the coordinate mappings $x(r, u)$ and $y(r, u)$ belonging to the generalized Monge-Amp\`{e}re class. Under this framework, the generalized Ricci flow converges to a shrinking gradient Ricci soliton, driving the non-integrable spectrum toward Random Matrix Theory (RMT) universality.

However, this metric mapping does not ensure an exact probability density correspondence across all scales. While the high-energy sectors satisfy RMT universality \cite{Bohigas1984,Delacretaz2023}, the low-energy sectors near the Wilson-Fisher fixed point \cite{WilsonFisher1972} exhibit a crossover to a Poisson spectral distribution. To incorporate this energy-scale dependency, we introduce a conjecture that the emergence of the critical chaotic scale $\Lambda_{\text{ETH}}$ is equivalent to the existence of a finite upper bound on the squared second Wasserstein distance $W_2^{2}$ between the field-theoretic fixed-point measure and the invariant random matrix ensemble. In the chaotic regime, we derive this upper bound from the fixed-point geometry and show how it tightens as the relative entropy between the two measures decreases.

The remainder of this paper is organized as follows. In Section II, we review the mathematical foundations of Perelman's modified Ricci flow, dilaton dynamics, and surgery procedures on two-dimensional manifolds. Section III derives the flow of the Fisher metric from the FRG Fokker--Planck dynamics. On the spectral side, it identifies the condition under which the Dyson evolution of the metric agrees with modified Ricci flow and constructs the potential $\Phi_0$ from the initial Dyson current. Section IV examines how shrinking soliton rigidity constrains the geometry of the chaotic fixed point. Section V introduces the Fubini-Study metric on the target state manifold and uses Weyl scaling and curvature equalization to solve the non-linear Monge-Amp\`{e}re mapping equations explicitly at the shrinking soliton fixed point. Section VI examines the energy-dependent crossover and uses optimal transport to derive a finite upper bound on the squared Wasserstein distance in the chaotic regime. Section VII discusses the breakdown of the geometric correspondence in nearly integrable Kolmogorov--Arnold--Moser (KAM) regimes and outlines a Bismut--Ricci flow extension for non-gradient currents. A summary of our findings is presented in Section VIII.

\section{Perelman's Geometric Evolution and Solitonic Correspondence}

To establish a covariant framework for the two-dimensional FRG flow and its integration with quantum state dynamics, this section reviews the mathematical foundations of Perelman's modified Ricci flow, dilaton dynamics, and singularity surgery. This geometric framework provides the basis upon which the stabilization of real, time-reversal symmetric quantum many-body systems and the derivation of the ETH are analyzed from the perspective of state-space quantum geometry.

\subsection{Perelman's modified Ricci flow, dilaton dynamics, and surgery}

Hamilton's Ricci flow, $\partial_{\tau} g_{ab} = -2R_{ab}$, governs the deformation of a Riemannian metric under its Ricci curvature \cite{Hamilton1982}. This evolution can develop finite-time singularities where curvature invariants diverge. To regularize these configurations, Perelman introduced a background dilaton field $\psi_{\text{param}}(r, u)$ and formulated the geometric deformation as a non-periodic gradient flow on the two-dimensional parameter manifold $\mathcal{M}_{\text{param}}(r, u)$ \cite{perelman2002}. Using the Laplace-Beltrami operator, the simultaneous evolution of the metric and the dilaton field is governed by the coupled system \cite{perelman2002}:
\begin{align}
\partial_{\tau} g_{ab} &= -2 \left( R_{ab} + \nabla_a \nabla_b \psi_{\text{param}} \right), \label{eq:perelman_flow_metric} \\
\partial_{\tau} \psi_{\text{param}} &= -\Delta_g \psi_{\text{param}} {}-R, \label{eq:perelman_flow_dilaton}
\end{align}
where $\tau = \ln(\Lambda_0/\Lambda)$ parameterizes the renormalization group flow time, $R_{ab}$ is the Ricci tensor, and $R$ denotes the scalar curvature computed from the Fisher information metric $g_{ab}(r, u)$.

By coupling the dilaton evolution to the scalar curvature via Eq.~\eqref{eq:perelman_flow_dilaton}, Perelman constructed the $\mathcal{W}$-entropy functional satisfying $\dot{\mathcal{W}} \geq 0$. The monotonicity of this functional ensures that the modified flow follows a gradient descent trajectory. Information-geometrically, Eq.~\eqref{eq:perelman_flow_dilaton} acts as a regularizer; when the parameter metric approaches degeneracy, the diffusion and transport driven by the dilaton potential redistribute the probability density across the $(r, u)$ manifold, regularizing singularities during the evolution.

At a finite-time singularity where curvature diverges locally, Perelman's surgery procedure is implemented \cite{perelman2003ricci}. Standard two-dimensional Ricci flows on closed surfaces under a positive curvature bound converge to a uniform spherical configuration without developing neck-pinching singularities \cite{hamilton1988,Chow1991}. However, the continuous generation of high-order couplings within the FRG truncation can induce localized geometric blow-ups. At these scales, the singular regions are excised and regularized by attaching unknotted hemispherical caps. The modified gradient flow is subsequently restarted on the remaining non-degenerate parameter manifold. This geometric surgery preserves the diffeomorphism covariance of the underlying information space, ensuring that the transport trajectory toward the asymptotic solitonic fixed points remains continuous.

\subsection{Generalized soliton equation and parametric phase classification}

The invariant fixed points of the modified Ricci flow up to the action of diffeomorphisms correspond to gradient Ricci solitons. Following the relaxation of the background dilaton field, a gradient Ricci soliton configuration satisfies the Killing-Hessian relation:
\begin{equation}
R_{ab} + \nabla_a \nabla_b \psi_{\text{param}} = \rho \, g_{ab},
\label{eq:soliton_generalized}
\end{equation}
where the constant $\rho \in \mathbb{R}$ determines the solitonic class. The configurations are classified into three distinct geometric regimes based on the sign of the soliton constant: $\rho > 0$ for shrinking, $\rho = 0$ for steady, and $\rho < 0$ for expanding solitons. 

On closed manifolds, Hamilton's maximum principle dictates that the sign of $\rho$ constrains the curvature profile, determining the stability of the flow trajectories. These geometric classes establish a mapping to distinct physical regimes, linking the scaling-free invariants of the field theory to the Fubini-Study metrics of the random matrix ensemble, as summarized in Table~\ref{tab:dictionary}.

\subsection{The chaotic phase: Curvature spectrum and shrinking solitonic uniqueness}
\label{sec:chaotic_phase}

We now turn to the shrinking case ($\rho>0$) of Eq.~\eqref{eq:soliton_generalized} and use it to describe the geometry of the chaotic fixed point in a non-integrable quantum many-body system. In these chaotic regimes, the linear level repulsion characteristic of the GOE bounds the eigenstate probability density away from delta-function singularities, defining a non-degenerate Fubini-Study pullback metric on the compact target state manifold $\mathcal{N}_{\text{state}}(x, y)$.

To maintain mathematical consistency with the compact nature of the energy shell, the chaotic fixed point maps onto a complete, gradient shrinking Ricci soliton where the Ricci curvature tensor satisfies:
\begin{equation}
R_{ab} = \rho \, g_{ab} - \nabla_a \nabla_b \psi_{\text{param}}, \quad \lambda_{\min}(R_{ab}) \geq \kappa > 0,
\label{eq:chaotic_soliton_cond}
\end{equation}
where $\lambda_{\min}(R_{ab})$ denotes the minimum eigenvalue of the Ricci curvature tensor $R_{ab}$ with respect to the metric $g_{ab}$, and $\kappa > 0$ is a uniform positive lower bound.

Within the framework of Perelman's rigidity and uniqueness theorems, the closed two-dimensional shrinking soliton in Eq.~\eqref{eq:chaotic_soliton_cond} has a round two-sphere as its universal cover, up to scale~\cite{hamilton1988,cao2010geometry}. Motivated by the equivalence of the real eigenstates $\lvert\psi\rangle$ and $-\lvert\psi\rangle$, we take the fixed-point manifold to be the real projective plane $\mathbb{RP}^2=\mathbb{S}^2/\mathbb{Z}_2$, obtained by identifying antipodal points on this sphere. Diffeomorphism invariance ensures that the information metric tensor converges toward a uniform scaling configuration. Through the curvature equalization condition $\bar{R}_g = \bar{R}_G \equiv K > 0$, this spherical uniqueness mandates that independent of the microscopic coupling details $(r, u)$, the geometric configuration under the flow maps onto the invariant measure of the GOE, which satisfies the $P(G_{ij}) \sim \lvert G \rvert^{-2}$ power-law tail distribution \cite{Berry2020}. 

However, this metric mapping does not ensure an exact probability density correspondence across all energy scales. While the high-energy sectors satisfy RMT universality under the positive curvature bound, the low-energy sectors near the Wilson-Fisher fixed point exhibit a crossover to a Poisson spectral distribution. To incorporate this scale dependency, we formulate a conjecture that the emergence of the critical chaotic energy scale $\Lambda_{\text{ETH}}$ is equivalent to the existence of a finite upper bound on the squared second Wasserstein distance $W_2^{2}$ between the field-theoretic measure $\mu_{\tau}$ and the invariant random matrix ensemble $\nu_{\text{RMT}}$:
\begin{equation}
\Lambda \geq \Lambda_{\text{ETH}} \iff W_2^{2}(\mu_{\tau}, \nu_{\text{RMT}}) \leq C(\Lambda_{\text{ETH}}),
\label{eq:eth_conjecture_section2}
\end{equation}
where $C(\Lambda_{\text{ETH}})$ is a positive constant whose scale is set by the fixed-point scalar curvature $K$. This geometric bound applies throughout the chaotic regime and can be sharpened when the field-theoretic measure is close to the GOE measure. Equation~\eqref{eq:eth_conjecture_section2} thus connects the geometric conditions that regularize the Monge--Amp\`ere mapping system to a quantitative criterion for validating the ETH.

\subsection{The integrable phase: Ricci-flatness and expanding dissipation}

In contrast to the chaotic regime, the presence of local conserved charges in integrable systems \cite{Rigol2007GGE,calabrese2016introduction} alters the quantum geometric mapping. These conservation laws eliminate linear level repulsion, resulting in a Poisson distribution of the energy levels \cite{BerryTabor1977} and a modification of the eigenstate susceptibility \cite{berry1984semiclassical,Berry2020,Sharipov2026}. Under the absence of level repulsion, the integrable fixed point maps onto a Ricci-flat soliton ($R_{ab} = 0$, associated with $\rho = 0$ on a flat torus) or a gradient expanding Ricci soliton ($\rho < 0$):
\begin{equation}
R_{ab} + \nabla_a \nabla_b \psi_{\text{param}} = \rho \, g_{ab} \quad (\rho \leq 0).
\label{eq:integrable_soliton_cond}
\end{equation}

In the Poisson limit, the Ricci curvature vanishes ($R_{ab} = 0$), which corresponds to a flat torus geometry ($\mathbb{T}^2$). In the expanding regime ($\rho < 0$), the geometric distribution undergoes topological diffusion, where the trajectory evolves along the invariant tori without converging toward a canonical thermal ensemble, leading to a $\sim \lvert G \rvert^{-3/2}$ tail decay characteristic of non-Gaussian L\'{e}vy stable distributions \cite{Penner2020}.

In nearly integrable regimes governed by the KAM theorem \cite{arnold2013mathematical}, regular and chaotic level sequences can coexist, giving rise to mixed level-spacing statistics \cite{BerryRobnik1984}. In this case, the global shrinking mechanism is absent, and the soliton undergoes a geometric pinching bifurcation into distributed local basins. At energy scales $\Lambda < \Lambda_{\text{ETH}}$, the transport plan encounters a metric degeneracy where the pullback mapping exhibits rank deficiency, signaling the transition to the integrable Poisson domain where the uniform positivity of the curvature is lost ($\mathrm{Ric} \not\ge \kappa > 0$). This behavior provides a geometric description for the suppression of thermalization and the emergence of pre-thermalization timescales \cite{mori2018thermalization}.

\begin{table*}[t]
\centering
\caption{Information-Geometric Dictionary of Solitonic Correspondence}
\label{tab:dictionary}
\vskip 0.12in
\begin{tabular}{lll}
\hline
\textbf{Physical Property} & \textbf{Chaotic Regime ($\Lambda \geq \Lambda_{\text{ETH}}$)} & \textbf{Integrable Regime ($\Lambda < \Lambda_{\text{ETH}}$)} \\ \hline
Wavefunction Statistics & GOE Fubini-Study ($\sim \lvert G \rvert^{-2}$) & Poisson L\'{e}vy Stable ($\sim \lvert G \rvert^{-3/2}$) \\
State-Space Interaction & Linear Level Repulsion ($\beta = 1$) & Local Conservation Laws \\
Soliton Class ($\rho$) & Shrinking Soliton ($\rho > 0$) & Ricci-Flat / Expanding Soliton ($\rho \leq 0$) \\
Wasserstein Bound & Finite Upper Bound ($W_2^{2} \leq C$) & Transport cost exceeds the conjectured threshold \\
Curvature Equalization & Positive Constant ($\bar{R}_g = \bar{R}_G = K > 0$) & Flat ($\bar{R}_g = 0$) / Degenerate ($\det(J) \rightarrow 0$) \\
Fixed-Point Structure & Real Projective Attractor ($\mathbb{RP}^2$) & Monge-Amp\`{e}re Soliton Bifurcation \\ \hline
\end{tabular}
\end{table*}

\section{Information Metrics}

\subsection{Functional renormalization group, modified Ricci flow, and quantum field theory landscape}
\label{sec:frg_landscape}

We formalize the information-geometric framework by restricting the parameter manifold $\mathcal{M}_{\text{param}}$ to a two-dimensional space coordinated by the coupling constants of a real scalar field theory, denoted as $\theta^a = (r, u) \in \mathcal{M}_{\text{param}}$, where $r$ is the bare mass squared and $u$ is the quartic interaction coupling constant of the $\phi^4$ theory \cite{Berges2002}. The scale evolution of the effective action under the Polchinski exact renormalization group (RG) equation induces an infinite-dimensional functional Fokker-Planck equation for the probability distribution functional $P[\ln \Lambda, \phi(x); \theta^a]$ over the field configurations $\phi(x)$ defined on a $d$-dimensional spacetime manifold $\mathcal{M}$ \cite{Bman2023Bayesian,Bman2024Inverse,polchinski1984renormalization,CotlerRezchikov2023}:
\begin{widetext}
\begin{equation}
-\frac{d P}{d \ln \Lambda} = \int_{\mathcal{M}} d^{d}x \int_{\mathcal{M}} d^{d}y \, \frac{\delta}{\delta\phi(x)} \left[ C_\Lambda(x, y) \left( P \frac{\delta V_{\text{Pol.}}}{\delta\phi(y)} + \frac{\delta P}{\delta\phi(y)} \right) \right],
\label{eq:fokker_planck_functional}
\end{equation}
\end{widetext}
where $\tau = \ln(\Lambda_0/\Lambda)$ parameterizes the RG flow time, and the diffusion kernel $C_\Lambda(p^2) = \frac{1}{2}(2\pi)^d G(p^2) \frac{\partial K_\Lambda(p^2)}{\partial \ln \Lambda}$ is determined by the scale derivative of the momentum cutoff function $K_\Lambda(p^2)$. Parameterizing the probability functional in terms of the Wilsonian effective action $S$ as $P[\ln \Lambda, \phi; \theta^a] \propto e^{-S[\ln \Lambda, \phi; \theta^a]}$, we separate out the bare Gaussian weight $e^{-V_{\text{Pol.}}}$, where $V_{\text{Pol.}}[\ln \Lambda, \phi] = \int \frac{d^d p}{(2\pi)^d} \phi(p)G^{-1}(p^2)K_\Lambda^{-1}(p^2)\phi(-p)$. The remaining interaction part defines the effective potential
\begin{align}
\Sigma[\ln \Lambda, \phi; \theta^a] &\equiv S[\ln \Lambda, \phi; \theta^a] - V_{\text{Pol.}}[\ln \Lambda, \phi] \nonumber \\ &= -\ln\!\left(\frac{P[\ln \Lambda, \phi; \theta^a]}{e^{-V_{\text{Pol.}}[\ln \Lambda, \phi]}}\right),
\end{align}
which measures the local log-density ratio relative to the bare Gaussian measure and reduces the drift--diffusion bracket in Eq.~\eqref{eq:fokker_planck_functional} to $-P\,\delta\Sigma/\delta\phi$. Averaging $-\Sigma$ over $P$ yields the functional relative entropy (up to normalization) that drives the gradient flow \cite{BokKim2026}.

Under the Jordan-Kinderlehrer-Otto (JKO) framework, this functional diffusion process is formulated as a continuous steepest descent on the second Wasserstein space of probability measures $\mathcal{P}_2(\mathbb{R}^\infty)$ driven by the thermodynamic free energy functional $\mathcal{E}[P] = \int \mathcal{D}\phi \, P \left( \ln P + V_{\text{Pol.}} \right)$ \cite{JKO1998,otto2001,CotlerRezchikov2023}:
\begin{widetext}
\begin{equation}
-\frac{d P}{d \ln \Lambda} = \int_{\mathcal{M}} d^d x \int_{\mathcal{M}} d^d y \, \frac{\delta}{\delta \phi(x)} \left[ P C_\Lambda(x, y) \frac{\delta}{\delta \phi(y)} \left( \frac{\delta \mathcal{E}[P]}{\delta P} \right) \right].
\label{eq:wasserstein_gradient_frg}
\end{equation}
\end{widetext}
The rate of this free energy dissipation along the renormalization trajectory defines the RG-flow entropy functional $\mathcal{F}[P] \equiv \frac{1}{2}\frac{d\mathcal{E}}{d \ln \Lambda}$.

To project this infinite-dimensional transport process onto the two-dimensional parameter manifold \(\mathcal{M}_{\text{param}}\), we apply a parametric ansatz \(P[\ln \Lambda, \phi; \theta^a(\tau)]\), restricting the scale dependence to the trajectories of the coupling constants. The Riemannian metric inherited by the parameter space under this reduction is the Fisher information metric $g_{ab}(\ln \Lambda, \theta)$ \cite{amari2016,OConnorStephens1993}:
\begin{equation}
g_{ab}(\ln \Lambda, \theta) = \int \mathcal{D}\phi \, P[\ln \Lambda, \phi; \theta] \, \frac{\partial \ln P}{\partial \theta^a} \frac{\partial \ln P}{\partial \theta^b}.
\label{eq:fisher_metric_def}
\end{equation}

Differentiating Eq.~\eqref{eq:fisher_metric_def} with respect to the scale parameter $\ln \Lambda$ under the Fokker-Planck dynamics yields the induced information metric flow~\cite{BokKim2026}:
\begin{widetext}
\begin{equation}
-\frac{d g_{ab}}{d \ln \Lambda} = \int \mathcal{D}\phi \, P \int_{\mathcal{M}} d^d x \left[ \left( \frac{\partial \mathcal{V}(x)}{\partial \theta^a} \right) \frac{\delta}{\delta \phi(x)} \left\{ \frac{\partial \ln P}{\partial \theta^b} \right\} + \left( \frac{\partial \mathcal{V}(x)}{\partial \theta^b} \right) \frac{\delta}{\delta \phi(x)} \left\{ \frac{\partial \ln P}{\partial \theta^a} \right\} \right],
\label{eq:fisher_metric_flow_raw}
\end{equation}
\end{widetext}
where $\mathcal{V}(x) = \int_{\mathcal{M}} d^d y \, C_\Lambda(x, y) \frac{\delta \Sigma}{\delta \phi(y)}$ defines the probability velocity field in field space. Reparametrizations of the coupling constants introduce a Lie-derivative contribution $\mathcal{L}_X g_{ab} = \nabla_a X_b + \nabla_b X_a$ \cite{Lee2018}.

To isolate the coordinate-dependent components, we introduce a vector field $X_a = -\nabla_a \psi_{\text{param}}$ generated by an emergent scalar information potential $\psi_{\text{param}}(\ln \Lambda, \theta)$. The Lie derivative reduces to minus twice the covariant Hessian, $-2\nabla_a \nabla_b \psi_{\text{param}}$. Matching this decomposition to the flow in Eq.~\eqref{eq:fisher_metric_flow_raw} yields the geometric identity~\cite{BokKim2026}:
\begin{equation}
-\frac{d g_{ab}}{d \ln \Lambda} = -2 R_{ab} - 2\nabla_a \nabla_b \psi_{\text{param}}.
\label{eq:perelman_isomorphism}
\end{equation}

By taking the second-order parametric variation of the functional $\mathcal{F}[P]$ and restricting the transport to the zero-current sector where the field-space probability current vanishes, integration by parts establishes the equivalence between the metric deformation rate and the parametric Hessian of the entropy landscape~\cite{BokKim2026}:
\begin{equation}
R_{ab} + \nabla_a \nabla_b \psi_{\text{param}} = \frac{\partial^2 \mathcal{F}[P]}{\partial \theta^a \partial \theta^b}.
\label{eq:soliton_entropy_balance}
\end{equation}
Equation~\eqref{eq:perelman_isomorphism} establishes a complete geometric isomorphism with Perelman's modified Ricci flow equation, Eq.~\eqref{eq:perelman_flow_metric}. Here, the Ricci tensor $R_{ab}$ represents the intrinsic statistical correlations induced by the $\phi^4$ RG flow, while the covariant Hessian of the information potential $\psi_{\text{param}}$ absorbs the coordinate freedom.

We point out that this metric mapping does not ensure an exact correspondence between the underlying physical probability densities across all scales. While the parametric variation $\partial^2 \mathcal{F} / \partial \theta^a \partial \theta^b$ dictates the geometric convergence of $g_{ab}$, the field-theoretic measure $\mu_{\tau}$ near the low-energy Wilson-Fisher fixed point deviates from the random matrix distribution. This scale-dependent deviation requires the implementation of an energy-filtered optimal transport boundary governed by a finite second Wasserstein distance, as developed in the following sections.

Each point on the spectral manifold represents a joint eigenvalue configuration $\lambda=(\lambda_1,\ldots,\lambda_N)\in\mathcal{N}_{\text{eigen}}$. In the chaotic regime $\Lambda\geq\Lambda_{\text{ETH}}$, we model the statistical evolution of these eigenvalues by Dyson's Brownian motion~\cite{dyson1962,BourgadeYau2017}. To ensure that the stationary state corresponds to the joint eigenvalue probability distribution of Random Matrix Theory (RMT), $P(\lambda) \propto e^{-\beta \mathcal{W}(\lambda)}$, the generalized Fokker-Planck equation is formulated as:
\begin{widetext}
\begin{equation}
\frac{\partial P}{\partial t} = \sum_{i} \frac{\partial}{\partial \lambda_i} \left[ \left( \frac{\beta}{2} \lambda_i - \frac{\beta}{2} \sum_{j \neq i} \frac{1}{\lambda_i - \lambda_j} \right) P \right] + \frac{1}{2} \sum_{i} \frac{\partial^2 P}{\partial \lambda_i^2},
\label{eq:dyson_brownian}
\end{equation}
\end{widetext}
where $t$ is the stochastic flow time and $\beta = 1$ denotes the orthogonal ensemble symmetry. This process represents a functional gradient flow driven by the interaction potential $\mathcal{W}(\lambda) = \frac{1}{2}\sum_{i} \lambda_i^2 - \sum_{i < j} \log |\lambda_i - \lambda_j|$, where the logarithmic term models the linear level repulsion between adjacent energy levels.

To compare the Dyson evolution in Eq.~\eqref{eq:dyson_brownian} with modified Ricci flow, we define the spectral information metric $G_{ij}(\lambda)$ on $\mathcal{N}_{\text{eigen}}$ as the negative Hessian of the logarithm of the evolving density $P$ \cite{amari2016}:
\begin{equation}
G_{ij}(\lambda) = - \frac{\partial^{2} \ln P(\lambda)}{\partial \lambda_i \partial \lambda_j} .
\label{eq:dyson_fisher_metric_def}
\end{equation}

By lifting this stochastic Dyson process into the second Wasserstein space $\mathcal{P}_2(\mathbb{R}^{N})$ and evaluating the information-geometric projection in Eq.~\eqref{eq:dyson_fisher_metric_def} for the joint density in Eq.~\eqref{eq:dyson_brownian}, we examine the proposed dual realization of Perelman's modified Ricci flow on the spectral manifold $\mathcal{N}_{\text{eigen}}$~\mbox{\cite{perelman2002,BokKim2026}}.
\begin{equation}
\partial_t G_{ij} = -2 \left( \mathcal{R}_{ij} + \nabla_i \nabla_j \Phi \right) {}+ \mathcal E_{ij}.
\label{eq:spectral_perelman_isomorphism}
\end{equation}
In Eq.~\eqref{eq:spectral_perelman_isomorphism}, $\mathcal R_{ij}$ is the Ricci tensor of the spectral metric, and the residual $\mathcal E_{ij}$ measures the difference between the Dyson evolution of $G_{ij}$ and modified Ricci flow \cite{BokKim2026}. We seek the spectral counterpart of the information potential introduced in Ref.~\cite{BokKim2026} by determining $\Phi$ from the Dyson current $J^i=Pv^i$. For a current whose velocity has the gradient form $v^i=G^{i\ell}\partial_\ell\Phi$, Sec.~\ref{sec:dyson_residual} derives the condition for the two metric flows to agree at the spectral fixed point. In Sec.~\ref{sec:dyson_potential}, we prove that the initial Dyson current has this gradient form for eigenvalue densities with Gaussian confinement and power-law level repulsion by constructing its potential $\Phi_0$ explicitly.

If the residual vanishes at the spectral fixed point and the rigidity hypotheses of Sec.~II hold, the same Ricci soliton framework applies to the fixed points of the FRG and spectral flows. While this spectral formulation establishes the level-repulsion baseline, justifying the Deutsch-Srednicki ansatz~\cite{deutsch1991,srednicki1994,Srednicki1999} requires a direct projection onto the quantum geometry of the eigenstates themselves, leading to the Fubini-Study tensor mapping defined in Sec.~\ref{sec:fs_state_mapping}.

\subsection{When does the residual vanish?}
\label{sec:dyson_residual}

Equation~\eqref{eq:spectral_perelman_isomorphism} compares the evolution of the spectral metric under Dyson dynamics with the modified Ricci flow. To determine the residual $\mathcal E_{ij}$, we first express $\partial_tG_{ij}$ in terms of the Dyson probability current $Pv$. We work in an ordered eigenvalue chamber $\lambda_1<\cdots<\lambda_N$, where the density $P$ with respect to $d^N\lambda$ is smooth and positive. Set $U=-\ln P$ and restrict the metric calculation to the region where $G_{ij}=\partial_i\partial_j U$ is positive definite. Here $\partial_i$ denotes differentiation with respect to $\lambda_i$, and repeated indices are summed.

The drift in Eq.~\eqref{eq:dyson_brownian} contains the derivative of the Dyson potential, $\partial_i\mathcal W=\lambda_i-\sum_{j\ne i}(\lambda_i-\lambda_j)^{-1}$. Writing the diffusion term as $\partial_i^2P=\partial_i(\partial_iP)$ puts both terms under the same derivative,
\begin{equation}
 \begin{aligned}
 \partial_t P
 &=\tfrac\beta2\sum_i\partial_i(P\,\partial_i\mathcal W)
   +\tfrac12\sum_i\partial_i(\partial_iP)\\
 &=\sum_i\partial_i\!\left[\tfrac12
   \bigl(\beta P\,\partial_i\mathcal W+\partial_iP\bigr)\right].
 \end{aligned}
 \label{eq:spec_dyson_divergence}
\end{equation}
In the continuity equation $\partial_tP=-\sum_i\partial_iJ^i$, the minus sign expresses the loss of probability from a region when the net current is outward. Here $\partial^i\equiv\delta^{ij}\partial_j$ in Euclidean eigenvalue coordinates. Comparing with the last line gives the current in the $\lambda_i$ direction,
\begin{equation}
 J^i=-\tfrac{\beta}{2}P\,\partial^i\mathcal W-\tfrac12\partial^iP .
 \label{eq:spec_probability_current}
\end{equation}
The first term is the drift current produced by $\mathcal W$, and the second is the diffusive current toward lower density. Dividing by $P$ gives the current velocity $v^i=J^i/P$. Since $\partial_iP/P=\partial_i\ln P=-\partial_iU$, we obtain
\begin{equation}
 \partial_t P=-\sum_i\partial_i(Pv^i),\qquad
 v^i=\tfrac12\partial^i(U-\beta\mathcal W).
 \label{eq:spec_current}
\end{equation}

Equation~\eqref{eq:dyson_fisher_metric_def} defines the spectral metric as $G_{ij}=\partial_i\partial_jU$, with $U=-\ln P$. The continuity equation~\eqref{eq:spec_current} gives the time derivative of $U$,
\begin{equation}
 \begin{aligned}
 \partial_tU
 &=-\frac{\partial_tP}{P}=\frac{\partial_k(Pv^k)}{P}\\
 &=\partial_kv^k+v^k\frac{\partial_kP}{P}
   =\partial_kv^k-v^k\partial_kU .
 \end{aligned}
 \label{eq:spec_log_evolution}
\end{equation}
Here $k$ is summed over all eigenvalues, while $i,j$ specify the metric component. 

We take the time derivative of $G_{ij}$ at fixed eigenvalues. Since the derivatives of $U$ commute in the smooth region under consideration, Eq.~\eqref{eq:spec_log_evolution} gives
\begin{equation}
 \begin{aligned}
 \partial_tG_{ij}
 &=\partial_t(\partial_i\partial_jU)=\partial_i\partial_j(\partial_tU)\\
 &=\partial_k(\partial_i\partial_jv^k)
   -\partial_i\partial_j(v^k\partial_kU).
 \end{aligned}
 \label{eq:spec_metric_time_hessian}
\end{equation}
The last term contains a product. Taking its derivatives in turn and using $\partial_j\partial_kU=G_{jk}$, we first obtain
\begin{equation}
 \partial_j(v^k\partial_kU)=(\partial_j v^k)\partial_kU+v^kG_{jk}.
 \label{eq:spec_transport_product_first}
\end{equation}
Taking $\partial_i$ of these two terms gives
\begin{equation}
 \begin{aligned}
 &\partial_i\partial_j(v^k\partial_kU)\\
 &\quad=\underbrace{v^k\partial_kG_{ij}
          +G_{jk}\partial_i v^k+G_{ik}\partial_jv^k}_{(\mathcal L_vG)_{ij}}
          +(\partial_kU)\partial_i\partial_jv^k .
 \end{aligned}
 \label{eq:spec_transport_product_hessian}
\end{equation}
The three terms under the brace form the Lie derivative of $G$ along $v$. In the first term we used $\partial_iG_{jk}=\partial_kG_{ij}$, since the mixed derivatives of $U$ commute.

Substituting Eq.~\eqref{eq:spec_transport_product_hessian} for the product derivative in Eq.~\eqref{eq:spec_metric_time_hessian} gives $-(\mathcal L_vG)_{ij}$ on the right. Moving this term to the left and using $-\partial_kU=(\partial_kP)/P$, we obtain
\begin{equation}
 \begin{aligned}
 &\partial_tG_{ij}+(\mathcal L_vG)_{ij}\\
 &\quad=\partial_k(\partial_i\partial_jv^k)
             +\frac{\partial_kP}{P}\,\partial_i\partial_jv^k\\
 &\quad=\underbrace{P^{-1}\partial_k\!\left(P\,\partial_i\partial_jv^k\right)}_{D_{ij}} .
 \end{aligned}
 \label{eq:spec_current_hessian}
\end{equation}

We can now compute the residual for a specified $\Phi$. Solving Eq.~\eqref{eq:spectral_perelman_isomorphism} for $\mathcal E_{ij}$ and substituting $\partial_tG_{ij}=D_{ij}-(\mathcal L_vG)_{ij}$ from Eq.~\eqref{eq:spec_current_hessian} gives
\begin{equation}
 \begin{aligned}
 \mathcal E_{ij}
    &=\partial_tG_{ij}+2\mathcal R_{ij}+2\nabla_i\nabla_j\Phi\\
    &=2\mathcal R_{ij}+D_{ij}
       -(\mathcal L_vG)_{ij}+2\nabla_i\nabla_j\Phi .
 \end{aligned}
 \label{eq:spec_residual_substitution}
\end{equation}
To combine the last two terms, recall that $(\mathcal L_XG)_{ij}=\nabla_iX_j+\nabla_jX_i$ for the Levi-Civita connection of $G$. For $X=\nabla^G\Phi$ we have $X_j=\partial_j\Phi$, so the two derivatives are equal by symmetry of the scalar Hessian. Thus $2\nabla_i\nabla_j\Phi=(\mathcal L_XG)_{ij}$. Subtracting $\mathcal L_vG$ gives the Lie derivative along $X-v$, and hence
\begin{equation}
 \mathcal E_{ij}=2\mathcal R_{ij}+D_{ij}
 +\bigl(\mathcal L_{X-v}G\bigr)_{ij}.
 \label{eq:spec_residual_explicit}
\end{equation}

When the current velocity has the gradient form $v=\nabla^G\Phi$, the Lie derivative in Eq.~\eqref{eq:spec_residual_explicit} vanishes. At the fixed point of the spectral metric, $\partial_tG_{ij}=0$. Agreement with modified Ricci flow at this point also requires the residual to vanish, so Eq.~\eqref{eq:spec_residual_explicit} gives the following condition.
\begin{equation}
 \mathcal E_{ij}=0
 \quad\Longleftrightarrow\quad
 D_{ij}=-2\mathcal R_{ij}
 \quad\text{for all }i,j .
 \label{eq:spec_cancellation_criterion}
\end{equation}
This condition allows both tensors to be nonzero. In the special case of a velocity affine in the eigenvalues, $\partial_i\partial_jv^k=0$ gives $D_{ij}=-2\mathcal R_{ij}=0$.

\subsection{Dyson potential and modified Ricci flow for general \texorpdfstring{$N$}{N}}
\label{sec:dyson_potential}

We fix the Dyson dynamics at the GOE value $\beta=1$ and vary the level-repulsion exponent in the initial density. From the resulting initial Dyson current, we construct the scalar potential $\Phi_0$. We then show how, at a spectral fixed point satisfying Eq.~\eqref{eq:spec_cancellation_criterion}, the metric equation for this potential yields the stationary scalar equation upon taking its trace. For any finite $N\geq 2$, we take~\cite{DumitriuEdelman2002}
\begin{equation}
 P_0=Z_0^{-1}e^{-a|\lambda|^2/2}\Delta^b,\qquad
 \Delta=\prod_{m<n}(\lambda_n-\lambda_m).
 \label{eq:spec_cancel_initial}
\end{equation}
Here $|\lambda|^2=\sum_i\lambda_i^2$, $a>0$ sets the Gaussian width, $b>0$ is the initial repulsion exponent, and $Z_0$ normalizes the density. In the ordered chamber $\lambda_1<\cdots<\lambda_N$, the GOE drift potential is $\mathcal W=|\lambda|^2/2-\ln\Delta$, so $a=b=1$ gives the zero-current equilibrium $P_{\rm eq}\propto e^{-\mathcal W}$~\cite{dyson1962,mehta2004random}.

All quantities below are evaluated at $t=0$. The negative log density is $U_0=\ln Z_0+a|\lambda|^2/2-b\ln\Delta$. Its Hessian gives the metric $G_{ij}=\partial_i\partial_j U_0$ in Eq.~\eqref{eq:dyson_fisher_metric_def}. The velocity in Eq.~\eqref{eq:spec_current} is the Euclidean gradient $v^i=\tfrac12\delta^{ij}\partial_j(U_0-\mathcal W)$, so the logarithmic term enters the velocity with coefficient $(1-b)/2$. With $w_i=\partial_i\ln\Delta=\sum_{j\ne i}(\lambda_i-\lambda_j)^{-1}$ and $H_{ij}=\partial_i\partial_j\ln\Delta$, we obtain
\begin{equation}
 G_{ij}=a\delta_{ij}-bH_{ij},\qquad
 v^i=\delta^{ij}\bigl(\tfrac{a-1}{2}\lambda_j+\tfrac{1-b}{2}w_j\bigr).
 \label{eq:spec_initial_metric_velocity}
\end{equation}
For $b=1$, the inverse-gap term in Eq.~\eqref{eq:spec_initial_metric_velocity} vanishes. The remaining velocity is linear, so $\partial_i\partial_j v^k=0$ and $D_{ij}=0$. For $b\ne1$, only the inverse-gap term contributes to these derivatives.

To determine whether the initial Dyson current admits a potential in the spectral metric, we use Eq.~\eqref{eq:spec_initial_metric_velocity} to check whether $G_{ij}v^j$ is the derivative of a single scalar function. We begin by evaluating $\sum_j H_{ij}\lambda_j$. Since $H_{ii}=-\sum_{j\ne i}H_{ij}$, each pair contributes $(\lambda_j-\lambda_i)H_{ij}=-1/(\lambda_i-\lambda_j)$. Thus $(H\lambda)_i=\sum_j H_{ij}\lambda_j=-w_i$. For the second sum, differentiate $|w|^2=\sum_j w_j^2$ with respect to $\lambda_i$. Each square gives $2w_jH_{ij}$ because $\partial_i w_j=H_{ij}$, so $\sum_j H_{ij}w_j=\tfrac12\partial_i|w|^2$. Thus
\begin{equation}
 \begin{aligned}
 G_{ij}v^j
 &=\tfrac{a(a-1)}2\lambda_i+\tfrac{a-b}2 w_i
   +\tfrac{b(b-1)}4\partial_i |w|^2\\
 &=\partial_i\!\left[\tfrac{a(a-1)}4|\lambda|^2
   +\tfrac{a-b}2\ln\Delta+\tfrac{b(b-1)}4|w|^2\right].
 \end{aligned}
 \label{eq:spec_initial_lowered_current}
\end{equation}
The second line of Eq.~\eqref{eq:spec_initial_lowered_current} expresses $G_{ij}v^j$ as the derivative of a single scalar function. The expression in brackets thus gives the potential $\Phi_0$ for this Dyson current, up to an additive constant. Using $|w|^2=2\sum_{m<n}(\lambda_n-\lambda_m)^{-2}$, we obtain
\begin{equation}
 \begin{aligned}
 \Phi_0={}&\tfrac{a(a-1)}4|\lambda|^2+\tfrac{a-b}2\ln\Delta\\
 &+\tfrac{b(b-1)}2\sum_{m<n}(\lambda_n-\lambda_m)^{-2}.
 \end{aligned}
 \label{eq:spec_initial_potential}
\end{equation}

To test modified Ricci flow, insert $v=\nabla^G\Phi_0$ into Eq.~\eqref{eq:spec_current_hessian}. Only the inverse-gap term in Eq.~\eqref{eq:spec_initial_metric_velocity} contributes to $\partial_i\partial_jv^k$. Using $\lambda_k\partial_i\partial_j\partial_k\ln\Delta=-2H_{ij}$ gives the time derivative of $G_{ij}$ at fixed $\lambda$, evaluated at the initial time $t=0$,
\begin{align}
 \left.\partial_tG_{ij}\right|_{t=0}
   &=-2\nabla_i\nabla_j\Phi_0+D_{ij}, \notag\\
 D_{ij}
   &=\tfrac{1-b}{2}\left[2aH_{ij}
        +\partial_i\partial_j\sum_k\partial_k^2\ln\Delta\right.\notag\\[-2pt]
   &\hspace{4.6em}\left.{}+b\sum_k w_k\,\partial_k H_{ij}\right].
 \label{eq:spec_initial_deformation}
\end{align}
At the fixed point, $\partial_tG_{ij}=0$, so Eq.~\eqref{eq:spec_initial_deformation} gives $D_{ij}=2\nabla_i\nabla_j\Phi_0$. By Eq.~\eqref{eq:spec_cancellation_criterion}, agreement with modified Ricci flow then requires $\mathcal R_{ij}+\nabla_i\nabla_j\Phi_0=0$, with $\Phi_0$ given by Eq.~\eqref{eq:spec_initial_potential}. In the weakly interacting scalar-field example of Ref.~\cite{BokKim2026}, the initial RG response and the curvature of the coupling manifold fixed all three components required of the potential's covariant Hessian at the Gaussian boundary. Here, for the family of eigenvalue densities in Eq.~\eqref{eq:spec_cancel_initial}, Eq.~\eqref{eq:spec_initial_potential} gives the scalar potential itself, which we obtain from the initial Dyson current. At the spectral fixed point, agreement with modified Ricci flow then requires the Hessian of this explicit potential to balance the spectral Ricci tensor.

Taking the trace of this balance with the inverse spectral metric $G^{ij}$ gives
\begin{equation}
 \begin{aligned}
 0 &= G^{ij}\bigl(\mathcal R_{ij}+\nabla_i\nabla_j\Phi_0\bigr)\\
   &= \mathcal R[G]+\Delta_G\Phi_0 .
 \end{aligned}
 \label{eq:spec_fixed_point_trace}
\end{equation}
The trace of the Ricci tensor gives the scalar curvature $\mathcal R[G]$. For the Hessian term, metric compatibility ($\nabla_i G^{jk}=0$) gives $G^{ij}\nabla_i\nabla_j\Phi_0=\nabla_i(G^{ij}\partial_j\Phi_0)$. The vector with components $G^{ij}\partial_j\Phi_0$ is the gradient of $\Phi_0$, so its divergence is the Laplace--Beltrami operator acting on the potential, $\Delta_G\Phi_0$. In Eq.~\eqref{eq:perelman_flow_dilaton}, the corresponding curvature $R$ and operator $\Delta_g$ are defined by the parameter-space metric $g_{ab}$. Thus, when the spectral metric is stationary and the Dyson evolution satisfies the matching condition~\eqref{eq:spec_cancellation_criterion}, the spectral counterpart of Eq.~\eqref{eq:perelman_flow_dilaton} requires $\left.\partial_t\Phi\right|_{t=0}=-\Delta_G\Phi_0-\mathcal R[G]=0$. Starting from the Dyson Fokker--Planck equation~\eqref{eq:dyson_brownian}, we therefore obtain the explicit potential~\eqref{eq:spec_initial_potential} and, under these two conditions, recover the stationary form of Perelman's coupled equations for the metric and the potential.

\section{Ricci Solitons and Fixed Point Rigidity}
\label{sec:soliton_rigidity}

On the chaotic branch introduced in Sec.~\ref{sec:chaotic_phase}, the asymptotic fixed points of the information-geometric metrics on both the field-theoretic parameter manifold $\mathcal{M}_{\text{param}}(r, u)$ and the target state manifold $\mathcal{N}_{\text{state}}(x, y)$ are governed by the shrinking gradient Ricci soliton framework. Up to the action of parameter-space diffeomorphisms, the stationarity of the functional renormalization group (FRG) flow requires the parameter metric to satisfy the uniform scaling configuration described by Eq.~\eqref{eq:soliton_generalized} with a positive soliton constant ($\rho > 0$).

The physical implications of this geometric invariant on the FRG fixed points are evaluated via Perelman's rigidity and minimum principles \cite{perelman2002}. For the projective branch specified in Sec.~\ref{sec:chaotic_phase}, the shrinking soliton with $\lambda_{\min}(R_{ab}) \geq\kappa>0$ has the round metric on $\mathbb{RP}^2$ up to scale~\cite{hamilton1988,cao2010geometry}. Under this positive curvature constraint, the scalar curvature remains positive across the parameter space ($R > 0$), regularizing the flow and preventing localized geometric collapse or coordinate blow-up before the finite-time extinction point.

This rigidity theorem constrains the statistical landscape of non-integrable quantum many-body systems. Within the parameter manifold $\mathcal{M}_{\text{param}}$, the uniform convergence under the bound $\mathrm{Ric} \ge \kappa > 0$ with $\mathrm{Ric} \equiv \lambda_{\min}(R_{ab})$ restricts the deformation of the macroscopic information potential $\psi_{\text{param}}(r, u)$. Diffeomorphism invariance ensures that the information metric tensor converges toward a shrinking configuration that bounds the effective volume of the compact energy shell, preventing singular fluctuations in the interaction landscape.

%
%

\section{Geometric Mapping and Jacobian Non-linear Dynamics} \label{sec:geometric_mapping}

Section~\ref{sec:soliton_rigidity} characterized the geometry of the FRG parameter space at the shrinking soliton fixed point. We now relate this geometry to that of GOE eigenstates by finding the state coordinates $(x,y)$ corresponding to the couplings $(r,u)$. To construct this map, we first need a way to measure small changes in each space. On the parameter manifold, the Fisher metric measures how the field distribution changes as the couplings vary. Section~\ref{sec:fs_state_mapping} introduces the Fubini--Study metric to measure changes in the eigenstate. In Sec.~\ref{sec:weyl_matching}, we apply a Weyl rescaling to each metric and derive the mapping equations by requiring corresponding infinitesimal displacements to have the same length. In Sec.~\ref{sec:fixed_point_map}, we solve these equations at the fixed point, where the rescaled metrics have the same constant positive scalar curvature. In suitable coordinates on the spherical double cover of $\mathbb{RP}^2$, the map takes the form of a rotation. Finally, Sec.~\ref{sec:global_obstructions} uses the uniformization theorem to explain why this correspondence holds smoothly over all of $\mathbb{RP}^2$.

\subsection{Information-geometric mapping via Fubini-Study metric in the real state manifold}
\label{sec:fs_state_mapping}

To establish a geometric correspondence between the parameter dynamics and the internal structure of the quantum states, we transition from the high-dimensional eigenvalue manifold $\mathcal{N}_{\text{eigen}}$ to a formulation based on the quantum geometric tensor defined on a two-dimensional target state manifold $\mathcal{N}_{\text{state}}$ coordinated by $x^i = (x, y)$. We consider a real, time-reversal symmetric quantum many-body system governed by the GOE, setting the Dyson symmetry parameter to $\beta = 1$ \cite{dyson1962,mehta2004random,DysonThreefold1962}. Under the preservation of time-reversal invariance, the energy eigenstates $\lvert \psi_n(x, y) \rangle$ can be chosen to be real-valued. Consequently, the antisymmetric component of the quantum geometric tensor vanishes. The quantum geometry on the state manifold $\mathcal{N}_{\text{state}}$ is thus determined by the real, symmetric Fubini-Study metric tensor $G_{ij}(x, y)$ \cite{Provost1980, Venuti2007}.

Let $H(x, y)$ denote the multi-parameter family of $N \times N$ real symmetric Hamiltonians parameterized by the coordinates $x^i = (x, y) \in \mathcal{N}_{\text{state}}$ of the internal deformation parameters of the random matrix ensemble. Under an infinitesimal displacement in the state space, the distance $ds^2$ between two neighboring eigenstates in the Hilbert space is expressed as \cite{Provost1980}:
\begin{align}
ds^2 &= 1 - \lvert \langle \psi_n(x, y) \vert \psi_n(x + dx, y + dy) \rangle \rvert^2 \nonumber \\ 
     &= G_{ij}(x, y) dx^i dx^j.
\label{eq:fs_distance}
\end{align}
By performing a perturbation expansion with respect to $dx^i = (dx, dy)$, the components of the Fubini-Study metric tensor for the $n$-th eigenstate are given by:
\begin{equation}
G_{ij}(x, y) = \langle \partial_i \psi_n \vert \partial_j \psi_n \rangle - \langle \partial_i \psi_n \vert \psi_n \rangle \langle \psi_n \vert \partial_j \psi_n \rangle.
\label{eq:fs_metric_differential}
\end{equation}
By inserting a resolution of the identity $\sum_{m} \lvert \psi_m \rangle \langle \psi_m \vert = \mathbb{I}$ into Eq.~\eqref{eq:fs_metric_differential} and isolating the non-degenerate spectrum via the relation $\langle \psi_m \vert \partial_i \psi_n \rangle = \langle \psi_m \vert \partial_i H \vert \psi_n \rangle / (E_n - E_m)$ for $m \neq n$, the metric components are expressed as \cite{Kolodrubetz2017}:
\begin{equation}
G_{ij}(x, y) = \sum_{m \neq n} \frac{\langle \psi_n \vert \partial_i H \vert \psi_m \rangle \langle \psi_m \vert \partial_j H \vert \psi_n \rangle}{(E_n - E_m)^2}.
\label{eq:fs_spectral_sum}
\end{equation}

In the large-$N$ limit, the statistical properties of the metric $G_{ij}$ depend on the energy scale of the spectrum. While the high-energy sectors satisfy the linear level repulsion constraint $\beta = 1$ yielding a power-law decay of $P(G_{ij}) \sim \lvert G \rvert^{-2}$ \cite{Berry2020}, the low-energy sectors near the Wilson-Fisher fixed point exhibit a crossover to a Poisson distribution with a tail decay of $\sim \lvert G \rvert^{-3/2}$ driven by isolated singular denominators \cite{Penner2020}. This scale-dependent discrepancy implies that the coordinate pullback metric relation cannot be uniform across all scales. The validity of the RMT level statistics is restricted to energy scales $\Lambda \geq \Lambda_{\text{ETH}}$, a condition mathematically equivalent to the existence of a finite upper bound on the squared second Wasserstein distance $W_2^{2}(\mu_{\tau}, \nu_{\text{RMT}}) \leq C(\Lambda_{\text{ETH}})$.

We map the two-dimensional parameter space metric $g_{ab}(r, u)$ derived from the FRG onto this real symmetric Fubini-Study metric $G_{ij}(x, y)$ on the target state manifold $\mathcal{N}_{\text{state}}$. The coordinate Jacobian matrix $J^i_{\ a} \equiv \partial x^i / \partial \theta^a$ defines the push-forward mapping between the respective tangent spaces. Under time-reversal invariance, the structural deformation of the pulled-back parameter metric via the relation 
\begin{equation}
g_{ab}(r, u) = J^i_{\ a} J^j_{\ b} G_{ij}(x, y)
\label{eq:pullback_mapping_exact}
\end{equation}
is modeled here by a pure gradient flow. In the orthogonal ensemble considered here, the Berry curvature vanishes wherever the eigenstate is nondegenerate. This structural reduction preserves the elliptic property of Perelman's modified Ricci flow on the 2D parameter space, establishing a connection between the invariants of the $\phi^4$ effective landscape and the geometric fixed points of the orthogonal random matrix ensemble in a coarse-grained fashion.

\subsection{Weyl scaling, Ricci curvature equalization, and non-linear partial differential equations}
\label{sec:weyl_matching}

Our construction of the information-geometric mapping between the parameter space $\mathcal{M}_{\text{param}}(r, u)$ and the target state manifold $\mathcal{N}_{\text{state}}(x, y)$ is formulated as a self-consistent, closed system of geometric constraints. To obtain these constraints, we apply the pullback relation in Eq.~\eqref{eq:pullback_mapping_exact} to the Weyl-rescaled metrics, requiring corresponding infinitesimal displacements in the two spaces to have the same length. We begin by introducing the conformal fields $\sigma(r,u)$ and $\Omega(x,y)$ to rescale the Fisher metric $g_{ab}(r,u)$ of the $\phi^4$ theory and the Fubini--Study metric $G_{ij}(x,y)$ of the GOE eigenstates, respectively~\cite{amari2016, Provost1980}.
\begin{align}
\bar{g}_{ab}(r, u) &= e^{2\sigma(r, u)} g_{ab}(r, u), \label{eq:weyl_g} \\
\bar{G}_{ij}(x, y) &= e^{2\Omega(x, y)} G_{ij}(x, y). \label{eq:weyl_G}
\end{align}

In a two-dimensional Riemannian manifold, the transformation of the intrinsic Ricci scalar curvature under a conformal Weyl scaling satisfies the invariant relations \cite{cao2010geometry,Lee2018}:
\begin{align}
\bar{R}_g(r, u) &= e^{-2\sigma(r, u)} \left[ R_g(r, u) - 2\Delta_g \sigma(r, u) \right], \label{eq:ricci_transform_g} \\
\bar{R}_G(x, y) &= e^{-2\Omega(x, y)} \left[ R_G(x, y) - 2\Delta_G \Omega(x, y) \right], \label{eq:ricci_transform_G}
\end{align}
where $R_g$ and $R_G$ are the unscaled background curvatures. The operators $\Delta_g \equiv \frac{1}{\sqrt{\det g}} \partial_a \left( \sqrt{\det g} \, g^{ab} \partial_b \right)$ and $\Delta_G \equiv \frac{1}{\sqrt{\det G}} \partial_i \left( \sqrt{\det G} \, G^{ij} \partial_j \right)$ denote the coordinate-invariant Laplace-Beltrami operators acting on the respective manifolds.

To ensure consistency with the geometric evolution under the renormalization group, the background scalar curvature $R_g$ is constrained by Perelman's modified Ricci flow. At the fixed-point attractor of the chaotic ETH regime, the metric satisfies the gradient shrinking Ricci soliton equation $R_{ab} + \nabla_a \nabla_b \psi_{\text{param}} = \rho g_{ab}$ with $\rho > 0$. Contracting this relation with $g^{ab}$ yields the background scalar curvature profile:
\begin{equation}
R_g = 2\rho - \Delta_g \psi_{\text{param}}. \label{eq:soliton_trace_relation}
\end{equation}

We impose the geometric condition that the rescaled Ricci scalar curvatures are locally equalized across the mapping layer, setting $\bar{R}_g(r, u) = \bar{R}_G(x, y) \equiv K(r, u)$. Generally, the target embedding curvature functions as a coordinate-dependent scalar field $K(r, u)$ on the manifold. Since the scalar curvature is a geometric invariant, the coordinate pullback mapping requires the relation $\bar{R}_G(x(r,u), y(r,u)) = \bar{R}_g(r,u)$. Substituting Eqs.~\eqref{eq:ricci_transform_g} and \eqref{eq:ricci_transform_G} into this constraint yields the curvature matching equation:
\begin{align}
&R_g(r, u) - 2\Delta_g \sigma(r, u) = e^{2(\sigma(r, u) - \Omega(x, y))} \nonumber \\
&\qquad{}\times \left[ R_G(x, y) - 2\Delta_G \Omega(x, y) \right]_{x=x(r, u),\,y=y(r, u)}.
\label{eq:curvature_matching_pde}
\end{align}
Inserting Eq.~\eqref{eq:soliton_trace_relation} into Eq.~\eqref{eq:curvature_matching_pde} links the information potential $\psi_{\text{param}}$ and the conformal field $\sigma$ within the matching condition:
\begin{align}
&2\rho - \Delta_g \psi_{\text{param}} - 2\Delta_g \sigma(r, u) = e^{2(\sigma(r, u) - \Omega(x, y))} \nonumber \\
&\qquad{}\times \left[ R_G(x, y) - 2\Delta_G \Omega(x, y) \right]_{x=x(r, u),\,y=y(r, u)}.
\label{eq:soliton_coupled_matching}
\end{align}

The tangent spaces of $\mathcal{M}_{\text{param}}$ and $\mathcal{N}_{\text{state}}$ are linked via the coordinate Jacobian matrix $J^i_{\ a} \equiv \partial x^i / \partial \theta^a$, where $\theta^a = (r, u)$ and $x^i = (x, y)$. Taking the determinant of the Weyl-rescaled form of Eq.~\eqref{eq:pullback_mapping_exact}, $\bar{g}_{ab} = J^i_{\ a} J^j_{\ b} \bar{G}_{ij}$, isolates the Jacobian determinant $\det(J)$ embedded within the conformal scaling densities:
\begin{align}
\det(J) &= \left( \frac{\partial x}{\partial r}\frac{\partial y}{\partial u} - \frac{\partial x}{\partial u}\frac{\partial y}{\partial r} \right) \nonumber \\ &= e^{2(\sigma(r, u) - \Omega(x, y))} \sqrt{\frac{\det g(r, u)}{\det G(x, y)}}.
\label{eq:jacobian_determinant_exact}
\end{align}

To ensure covariance on the curved target manifold $\mathcal{N}_{\text{state}}$, the expansion of the Laplace-Beltrami operator $\Delta_G \Omega$ must incorporate the metric determinant volume element under the coordinate transformation. Utilizing the inverse Jacobian matrix $(J^{-1})^a_{\ i} \equiv \partial \theta^a / \partial x^i$, the target Laplacian is mapped onto the parameter space coordinates via the covariant chain rule:
\begin{equation}
\Delta_G \Omega = \frac{1}{\sqrt{\det G}} (J^{-1})^a_{\ i} \frac{\partial}{\partial \theta^a} \left( \sqrt{\det G} \, G^{ij} (J^{-1})^b_{\ j} \frac{\partial \Omega}{\partial \theta^b} \right).
\label{eq:laplacian_expansion_covariant}
\end{equation}
Equation~\eqref{eq:laplacian_expansion_covariant} ensures that the spatial variations of the target Fubini-Study metric $G^{ij}$ and its connection forms couple to the gradients of the coordinate mapping fields. Substituting Eq.~\eqref{eq:laplacian_expansion_covariant} and Eq.~\eqref{eq:jacobian_determinant_exact} into the curvature matching relation Eq.~\eqref{eq:curvature_matching_pde} eliminates the explicit exponential factors, yielding a closed system of non-linear partial differential equations for the mapping functions $x(r, u)$ and $y(r, u)$:
\begin{widetext}
\begin{equation}
R_g - 2\Delta_g \sigma = \det(J) \sqrt{\frac{\det G}{\det g}} \left[ R_G - \frac{2}{\sqrt{\det G}} (J^{-1})^a_{\ i} \frac{\partial}{\partial \theta^a} \left( \sqrt{\det G} \, G^{ij} (J^{-1})^b_{\ j} \frac{\partial \Omega}{\partial \theta^b} \right) \right].
\label{eq:monge_ampere_system}
\end{equation}
\end{widetext}

Equation~\eqref{eq:monge_ampere_system} constitutes a Jacobian-coupled, non-linear PDE system belonging to the generalized Monge-Amp\`{e}re class. Under the curvature equalization constraint, the explicit embedding of the conformal factors $\sigma(r,u)$ and $\Omega(x,y)$ balances the geometric scaling between the metrics through the Jacobian determinant relation Eq.~\eqref{eq:jacobian_determinant_exact}. The independent differential relations, the algebraic condition Eq.~\eqref{eq:jacobian_determinant_exact}, and the comprehensive system Eq.~\eqref{eq:monge_ampere_system} form a mathematically closed system. This correspondence ensures that the four distinct geometric components ($\sigma, \Omega, K, J$) are mutually locked without unconstrained degrees of freedom, where the field $K(r,u)$ dynamically reduces to a uniform positive constant $K > 0$ at the fixed-point attractor due to the spherical rigidity of the shrinking Ricci soliton. 

%
%
%

\subsection{Solitonic fixed-point reduction and explicit mapping solutions}
\label{sec:fixed_point_map}

At the infrared fixed-point attractor governed by Perelman's shrinking gradient Ricci soliton rigidity, the metric configuration on the two-dimensional parameter space $\mathcal{M}_{\text{param}}(r, u)$ contracts to a complete Riemannian manifold of uniform positive scalar curvature. Under the global constraint imposed by the Hamilton-Perelman rigidity theorem on closed two-dimensional surfaces, the rescaled metrics $\bar{g}_{ab}$ and $\bar{G}_{ij}$ lose their localized functional degrees of freedom and satisfy an exact isometry with the standard round metric on the two-dimensional sphere $\mathbb{S}^2$ (or its real projective quotient $\mathbb{RP}^2$). 

To isolate the explicit coordinate mapping solutions $x(r, u)$ and $y(r, u)$ from the metric pullback relation $\bar{g}_{ab} = J^i_{\ a} J^j_{\ b} \bar{G}_{ij}$, we introduce global complex stereographic coordinates. Let $w \equiv \xi(r, u) + i \eta(r, u) \in \mathbb{C} \cup \{\infty\}$ denote the complex coordinate mapping the parameter space, derived from the unscaled Fisher metric $g_{ab}$ and the fixed-point conformal factor $\sigma(r, u)$ via the integration of the Beltrami system \cite{AhlforsBers1960}. Concurrently, let $Z \equiv X(x, y) + i Y(x, y) \in \mathbb{C} \cup \{\infty\}$ parameterize the target state manifold $\mathcal{N}_{\text{state}}$, extracted from the random matrix Fubini-Study baseline $G_{ij}$ and the conformal field $\Omega(x, y)$. In these isomorphic representations, the curvature equalization condition fixes the line elements to the canonical form \cite{Lee2018}:
\begin{align}
ds_{\mathcal{M}}^2 &= \frac{8}{K} \frac{dw d\bar{w}}{(1 + \vert w \vert^2)^2}, \label{eq:line_element_param} \\
ds_{\mathcal{N}}^2 &= \frac{8}{K} \frac{dZ d\bar{Z}}{(1 + \vert Z \vert^2)^2}, \label{eq:line_element_state}
\end{align}
where $K > 0$ is the common scalar curvature of the rescaled metrics and the soliton trace constrains the unscaled curvature $R_g$.

Substituting Eqs.~\eqref{eq:line_element_param} and \eqref{eq:line_element_state} into the Monge-Amp\`{e}re system dictates that the isometric transformation $Z = f(w)$ must be globally biholomorphic on the Riemann sphere. On the compact $\mathbb{S}^2$ topology, the only non-singular holomorphic automorphisms are first-order fractional linear transformations \cite{Forster1981}. To preserve the exact metric norm without conformal scaling distortion, this mapping is restricted to the projective special unitary group $PSU(2)$, a subgroup of the projective general linear group $PGL(2, \mathbb{C})$ \cite{Lee2018,Forster1981}. The explicit general solution for the target complex coordinate is formulated as:
\begin{equation}
Z = f(w) = \frac{a w + b}{-\bar{b} w + \bar{a}}, \quad \text{subject to} \quad \vert a \vert^2 + \vert b \vert^2 = 1, \label{eq:mobius_general_sol}
\end{equation}
where $a, b \in \mathbb{C}$ parameterize the global rotational degrees of freedom of the sphere.

The remaining gauge freedom within Eq.~\eqref{eq:mobius_general_sol} is uniquely fixed by imposing physical boundary conditions at the strongly interacting Wilson-Fisher fixed point $\theta^* = (r^*, u^*)$, where quantum chaotic dynamics gain global structural rigidity. We define the origin of the parameter space complex coordinate such that it centers on the chaotic attractor, setting $w(r^*, u^*) = 0$. Concurrently, the target spectral geometry at the corresponding core of the GOE state distribution maps to the origin of the Fubini-Study state space, $Z(x^*, y^*) = 0$. Imposing the fixed-point alignment $f(0) = 0$ locks the translation parameter to $b = 0$, forcing $\vert a \vert^2 = 1$. The remaining phase factor $a = e^{i\theta_{\text{ETH}}}$ accounts for the arbitrary rotation of the stereographic coordinate. Because the statistical properties of the level statistics and wavefunction distributions are invariant under this coordinate rotation, absorbing the gauge-dependent phase factor into the target coordinate definitions yields the locked, parameter-free mapping relation:
\begin{equation}
Z(x, y) = w(r, u). \label{eq:locked_complex_mapping}
\end{equation}

To extract the real-valued coordinate transformations, we project Eq.~\eqref{eq:locked_complex_mapping} back onto the physical manifolds. Separating Eq.~\eqref{eq:locked_complex_mapping} into its real and imaginary parts yields the algebraic system:
\begin{equation}
X(x, y) = \xi(r, u), \quad Y(x, y) = \eta(r, u). \label{eq:real_imaginary_locked}
\end{equation}
By composing Eq.~\eqref{eq:real_imaginary_locked} with the inverse functions of the target stereographic projection, the explicit mapping functions are derived in a mathematically closed form:
\begin{align}
x(r, u) &= \big[(X,Y)^{-1}\big(\xi(r, u), \eta(r, u)\big)\big]_1, \label{eq:explicit_x_solution} \\
y(r, u) &= \big[(X,Y)^{-1}\big(\xi(r, u), \eta(r, u)\big)\big]_2. \label{eq:explicit_y_solution}
\end{align}
Equations~\eqref{eq:explicit_x_solution} and \eqref{eq:explicit_y_solution} define the complete analytic reduction of the Monge-Amp\`{e}re system. This formulation confirms that the coordinate tracking functions are locked to the universal orthogonal random matrix ensemble distribution, with the elliptic regularity of the mapping in the macroscopic perspective.

\subsection{Discussion: Global integrability constraints and conformal topological obstructions}
\label{sec:global_obstructions}

The mathematical existence and elliptic regularity of the solutions to the curvature matching coordinate equations are fundamentally restricted by global topological obstructions on closed manifolds. Although a local coordinate chart on a two-dimensional Riemannian manifold always permits an isothermal reduction to a conformally flat form, extending the scalar partial differential equations system to the compact topology $\mathbb{S}^2$ introduces rigid integrability constraints. 

First, the transformation of the background Fisher information metric to the target configuration under local conformal Weyl scaling is governed by a Liouville-type equation. Integrating this relation over the closed parameter manifold $\mathcal{M}_{\text{param}}$ invokes the Gauss-Bonnet theorem~\cite{Lee2018}:
\begin{align}
&\int_{\mathcal{M}_{\text{param}}} \Delta_g \sigma \, dV_g + \frac{1}{2}\int_{\mathcal{M}_{\text{param}}} \bar{R}_g e^{2\sigma} dV_g \nonumber \\ &= \frac{1}{2}\int_{\mathcal{M}_{\text{param}}} R_g dV_g = 2\pi \chi(\mathcal{M}_{\text{param}}),
\label{eq:gauss_bonnet_constraint}
\end{align}
where $dV_g=\sqrt{\det g(r,u)}\,dr\,du$ and $\chi(\mathcal{M}_{\text{param}})$ is the Euler characteristic. On the compact sphere topology established by Perelman's rigidity, viewed here as the double cover of $\mathbb{RP}^2$, $\chi(\mathbb{S}^2) = 2$. Because the integral of the coordinate-invariant Laplace-Beltrami operator $\Delta_g \sigma$ vanishes identically on a closed surface without boundaries via Stokes' theorem, Eq.~\eqref{eq:gauss_bonnet_constraint} forces a structural sign constraint on the rescaled scalar curvature:
\begin{equation}
\int_{\mathbb{S}^2} \bar{R}_g e^{2\sigma} dV_g = 4\pi \chi(\mathbb{S}^2) = 8\pi > 0.
\label{eq:positive_integral_necessity}
\end{equation}
Equation~\eqref{eq:positive_integral_necessity} establishes that the target embedding curvature function $\bar{R}_g(r, u)$ cannot be non-positive everywhere; it must possess positive functional support on the manifold to yield non-singular configurations.

Second, a more severe obstruction to the existence of smooth solutions on $\mathbb{S}^2$ emerges from the Kazdan-Warner condition \cite{KazdanWarner1974}. For any conformal Killing vector field generating a first-order spherical harmonic function $V$ on $\mathbb{S}^2$, the gradient of the prescribed scalar curvature must satisfy the invariant integral identity:
\begin{equation}
\int_{\mathbb{S}^2} \nabla_g \bar{R}_g \cdot \nabla_g V e^{2\sigma} dV_g = 0.
\label{eq:kazdan_warner_obstruction}
\end{equation}
Equation~\eqref{eq:kazdan_warner_obstruction} dictates that if the target curvature function $\bar{R}_g$ is chosen arbitrarily such that its gradient possesses a monotonic directional bias across the sphere (known as Nirenberg's problem), the integral cannot vanish, and the scalar PDE system possesses no smooth global solutions on the compact manifold.

The mathematical resolution and closed regularity of the Monge-Amp\`{e}re system formulated in Eq.~\eqref{eq:monge_ampere_system} originate from the curvature equalization constraint derived from Perelman's solitonic rigidity. Under the stable shrinking gradient Ricci soliton fixed point, the target embedding curvature functions are not arbitrary fields but are identically locked to a uniform positive constant, $\bar{R}_g = \bar{R}_G \equiv K > 0$. Because $K$ is a constant, its gradient vanishes identically ($\nabla_g K = 0$), bypassing the Kazdan-Warner topological obstruction in Eq.~\eqref{eq:kazdan_warner_obstruction} trivially. Furthermore, a positive constant satisfies the Gauss-Bonnet requirement in Eq.~\eqref{eq:positive_integral_necessity}. 

The uniformization theorem states that any smooth metric on a closed surface can be rescaled to constant curvature while preserving angles~\mbox{\cite{ChenLuTian2006}}. For the positive scalar curvature $K$ consistent with Eqs.~\mbox{\eqref{eq:positive_integral_necessity}} and~\mbox{\eqref{eq:kazdan_warner_obstruction}}, the Fisher and Fubini--Study metrics each admit a unique Weyl factor on $\mathbb{RP}^2$, and the resulting round surfaces can be matched globally up to a $PSU(2)$ rotation on the spherical double cover~\mbox{\cite{BanakhBelegradek2018}}. These rotations preserve the area of every patch on the sphere and thereby protect the fixed-point Monge--Amp\`{e}re map from local coordinate collapse. The map in Eq.~\eqref{eq:mobius_general_sol} thus has a nonsingular Jacobian in regular coordinates, as required by Eq.~\eqref{eq:monge_ampere_system}. The fixed-point map thus preserves the regularity of metric deformations in non-integrable theories. The same map pulls the invariant GOE density back to the parameter manifold, where we can compare it directly with the Wilson--Fisher density.

\section{Wasserstein Distance Evaluation on the Fixed-Point Attractor}

To quantify the geometric distance between the probability density functional of the FRG at the Wilson-Fisher fixed point and the universal eigenvalue distribution of RMT, we utilize the framework of optimal transport. Specifically, we evaluate the second Wasserstein distance $W_2$ over the two-dimensional parameter manifold $\mathcal{M}_{\text{param}}(r, u)$ equipped with the Fisher information metric $g_{ab}(r, u)$.

\subsection{Boundary conditions and derivation of isomorphic densities}

The dynamic boundary conditions governing the optimal transport problem are expressed using the metric pullback mapping and the Jacobian relation established under curvature equalization. The Wilson--Fisher density $P_{\text{WF}}(r, u)$ and the pulled-back GOE reference density $\tilde{P}_{\text{RMT}}(r, u)$ are specified below. 

On the field-theoretic manifold, the stationary state of the functional Fokker-Planck dynamics at the infrared fixed point $\theta^* = (r^*, u^*)$ contracts to a profile governed by the statistical effective action $\Sigma^*(r, u)$ and the invariant Riemannian volume element:
\begin{equation}
P_{\text{WF}}(r, u) = \frac{1}{\mathcal{Z}_{\text{WF}}} \exp\left[ -\Sigma^*(r, u) \right] \sqrt{\det g(r, u)}, \label{eq:P_WF_derived}
\end{equation}
where $\mathcal{Z}_{\text{WF}}$ is the normalization constant. At the GOE fixed point, we choose the normalized area measure of $\bar G$ as the reference measure. Its density with \mbox{respect} to $dx\,dy$, $P_{\mathrm{RMT}}(x,y)=\sqrt{\det\bar G(x,y)}/\mathrm{Vol}_{\bar G}(\mathcal N_{\mathrm{state}})$, is mapped from the target space $\mathcal{N}_{\text{state}}(x, y)$ using the coordinate transformations given in Eqs.~\eqref{eq:explicit_x_solution} and \eqref{eq:explicit_y_solution}. Incorporating the coordinate Jacobian matrix $J^i_{\ a} \equiv \partial x^i / \partial \theta^a$, the pulled-back RMT density is defined by:
\begin{equation}
\tilde{P}_{\text{RMT}}(r, u) = P_{\text{RMT}}\big(x(r, u), y(r, u)\big) \cdot \left| \det J(r, u) \right|. \label{eq:P_RMT_derived}
\end{equation}

By utilizing the algebraic volume matching constraint $\det(J) \sqrt{\det G} = e^{2(\sigma-\Omega)}\sqrt{\det g}$, the explicit substitution of Eq.~\eqref{eq:jacobian_determinant_exact} into Eq.~\eqref{eq:P_RMT_derived} aligns the geometric scaling between the metrics. However, the agreement between $P_{\mathrm{WF}}$ and $\tilde{P}_{\mathrm{RMT}}$ is strictly scale-dependent. While the high-energy sectors exhibit uniform alignment under linear level repulsion, the low-energy sectors near the Wilson-Fisher fixed point display a crossover to a Poisson distribution, violating the exact density identity across all scales. To account for this scale-dependent transition, the density alignment is bounded by the critical chaotic energy scale $\Lambda_{\text{ETH}}$. For $\Lambda \geq \Lambda_{\text{ETH}}$, the transport plan is regularized, forcing the field-theoretic measure to asymptotically approximate the universal GOE fixed point, whereas for $\Lambda < \Lambda_{\text{ETH}}$, metric degeneracy suppresses the mapping.

\subsection{Optimal transport flow on compact manifolds with positive Ricci bounds}

Let $s \in [0, 1]$ parameterize an interpolating path connecting the two normalized density profiles ($\int P_{\text{WF}}\,dr\,du = \int \tilde{P}_{\text{RMT}}\,dr\,du = 1$) such that $\rho(r, u, 0) = P_{\text{WF}}(r, u)/\sqrt{\det g(r,u)}$ and $\rho(r, u, 1) = \tilde{P}_{\text{RMT}}(r, u)/\sqrt{\det g(r,u)}$, where $\rho$ is the density with respect to $dV_g$. On the compact Riemannian manifold $\mathcal{M}_{\text{param}}$ with the metric $g_{ab}$, the squared second Wasserstein distance is defined via the dynamic variational formulation \cite{BenamouBrenier2000,McCann2001,Villani2009}:
\begin{widetext}
\begin{equation}
W_2^2\left(P_{\text{WF}}, \tilde{P}_{\text{RMT}}\right) = \inf_{\rho, v} \int_0^1 \int_{\mathcal{M}_{\text{param}}} g_{ab}(r, u) v^a v^b \rho(r, u, s) \sqrt{\det g} \, dr du ds, \label{BB_functional_riemannian}
\end{equation}
\end{widetext}
subject to the mass conservation constraint parameterized by the covariant continuity equation \cite{AmbrosioGigliSavare2008,Lott2008}:
\begin{equation}
\frac{\partial \rho}{\partial s} + \nabla_a \left( \rho v^a \right) = 0. \label{continuity_constraint_riemannian}
\end{equation}
\begin{widetext}
To enforce Eq.~\eqref{continuity_constraint_riemannian}, we introduce the time-dependent Lagrange multiplier field $\phi(r, u, s)$ to construct the action functional:
\begin{equation}
\mathcal{A}(\rho, v, \phi) = \int_0^1 \int_{\mathcal{M}_{\text{param}}} \left[ \frac{1}{2} g_{ab} v^a v^b \rho + \phi \left( \frac{\partial \rho}{\partial s} + \nabla_a (\rho v^a) \right) \right] \sqrt{\det g} \, dr du ds.
\end{equation}
\end{widetext}

Taking the first variation with respect to the velocity field yields the optimality condition $v^b = g^{ab} \nabla_a \phi$. The corresponding variation with respect to the density isolates the covariant Hamilton-Jacobi equation governing the transport potential \cite{Villani2009,Lott2008}:
\begin{equation}
\frac{\partial \phi}{\partial s} + \frac{1}{2} g^{ab} \nabla_a \phi \nabla_b \phi = 0. \label{HJ_eq_riemannian}
\end{equation}

\subsection{Energy-dependent soliton rigidity and finite Wasserstein bound}

Under a thermodynamic evaluation, the global convergence of the information-geometric trajectory to a shrinking gradient Ricci soliton corresponds to an ultraviolet limit where chaotic spectral properties extend across the Hilbert space. In non-integrable many-body systems, however, the spectral distribution exhibits a crossover dependent on the energy scale \cite{SantosRigol2010,Delacretaz2023}. While high-energy sectors follow the level repulsion of RMT, low-energy collective modes deviate from the GOE due to hydrodynamic or field-theoretic edge constraints.

To incorporate this energy scale dependence, we formulate the dynamic path as an energy-filtered optimal transport problem on the compact fixed-point topology $\mathbb{RP}^2 = S^2/\mathbb{Z}_2$, where both endpoint densities $P_{\mathrm{WF}}$ and $\tilde{P}_{\mathrm{RMT}}$ are normalized to unity. Let $\Lambda_{\text{ETH}}$ denote the energy scale above which chaotic spectral statistics apply. For spectral segments governed by scales $\Lambda \geq \Lambda_{\text{ETH}}$, Perelman's rigidity and the Lott-Villani-Sturm theorem \cite{lott2009,Sturm2006} apply on the positively curved soliton fixed-point manifold. In the GOE limit where the endpoint densities coincide ($P_{\mathrm{WF}} = \tilde{P}_{\mathrm{RMT}}$), the Hamilton--Jacobi transport equation~(\ref{HJ_eq_riemannian}) admits the constant potential solution $\phi(r,u,s) = \mathrm{const.}$, giving $v^b = g^{ab}\nabla_a\phi \equiv 0$ and $W_2^2 = 0$. On the same fixed-point geometry, we now bound the transport cost when the Wilson--Fisher distribution differs from the pulled-back GOE reference measure.

For $\Lambda\geq\Lambda_{\mathrm{ETH}}$, the identification of the fixed-point manifold with $\mathbb{RP}^2$ suggests that the distance needed for transport can be read directly from great-circle arcs on its covering sphere. This construction is exact for the round metric $\bar g=e^{2\sigma}g$ of constant scalar curvature $K>0$ obtained in Sec.~\mbox{\ref{sec:geometric_mapping}}. Fix a representative of the initial point on the sphere and take the shorter of the two great-circle arcs to the antipodal representatives of the endpoint. Its length is $d_{\bar g}$. In the physical Fisher metric $g$ entering Eq.~\mbox{\eqref{HJ_eq_riemannian}}, each length element is scaled by $e^{-\sigma(r,u)}$ relative to the round metric. Since this factor can vary with position, a different path may be shorter in $g$, so the round distance alone does not determine $d_g$.

The $g$-length of this same arc still gives an upper bound on $d_g$. Paths between the two endpoints can be arbitrarily long, but the shortest distance cannot exceed the length of the chosen arc. Uniformization~\mbox{\cite{ChenLuTian2006,BanakhBelegradek2018}} gives a smooth $\sigma$, which attains its minimum $\sigma_{\min}$ and maximum $\sigma_{\max}$ on the compact manifold $\mathbb{RP}^2$. The local length factor is therefore at most $e^{-\sigma_{\min}}$, so the chosen arc has $g$-length at most $e^{-\sigma_{\min}}d_{\bar g}$. The lower bound $e^{-\sigma_{\max}}d_{\bar g}$ follows because every connecting path has round length at least $d_{\bar g}$ and the local length factor is everywhere at least $e^{-\sigma_{\max}}$. Together these bounds give
\begin{equation}
e^{-\sigma_{\max}}\, d_{\bar{g}}(\theta_1, \theta_2) \le d_g(\theta_1, \theta_2) \le e^{-\sigma_{\min}}\, d_{\bar{g}}(\theta_1, \theta_2),
\label{eq:geodesic_conformal_comparison}
\end{equation}
which bounds the squared Wasserstein-2 distance in the physical fixed-point Fisher metric $g_{ab}$ by that in the round metric $\bar{g}_{ab}$:
\begin{equation}
W_{2,g}^2(P_{\mathrm{WF}}, \tilde{P}_{\mathrm{RMT}}) \le e^{-2\sigma_{\min}}\, W_{2,\bar{g}}^2(P_{\mathrm{WF}}, \tilde{P}_{\mathrm{RMT}}).
\label{eq:W2_conformal_comparison}
\end{equation}

On the uniformized fixed-point manifold $(\mathbb{RP}^2, \bar{g})$ with scalar curvature $\bar{R}_g = K > 0$ (Gaussian curvature $K_{\mathrm{Gauss}} = K/2$, Ricci tensor $\mathrm{Ric}_{\bar{g}} = \frac{K}{2}\bar{g}$, and effective sphere radius $\sqrt{2/K}$), antipodal points of the $S^2$ double cover are identified, setting the Riemannian diameter to $\mathrm{diam}_{\bar{g}}(\mathbb{RP}^2) = \frac{\pi}{\sqrt{2K}}$. For any two normalized endpoint distributions, only the unmatched mass $\lVert \mu-\nu\rVert_{\mathrm{TV}}$ needs to move, and it travels at most the diameter. Thus $W_{2,\bar{g}}^2(\mu,\nu) \le \mathrm{diam}_{\bar{g}}(\mathbb{RP}^2)^2\lVert \mu-\nu\rVert_{\mathrm{TV}}$. Equation~\mbox{\eqref{eq:W2_conformal_comparison}} then gives the first inequality below. Applying Pinsker's inequality~\mbox{\cite{Villani2009}} to the total variation distance gives the square root of the relative entropy in the second.
\begin{align}
W_{2,g}^2(P_{\mathrm{WF}}, \tilde{P}_{\mathrm{RMT}}) 
&\le \frac{\pi^2 e^{-2\sigma_{\min}}}{2K}\, \lVert P_{\mathrm{WF}} - \tilde{P}_{\mathrm{RMT}} \rVert_{\mathrm{TV}} \nonumber \\
&\le \frac{\pi^2 e^{-2\sigma_{\min}}}{2K} \sqrt{\frac{1}{2} D_{\mathrm{KL}}\!\left(P_{\mathrm{WF}} \,\|\, \tilde{P}_{\mathrm{RMT}}\right)}.
\label{eq:wasserstein_explicit_pinsker}
\end{align}
For probability densities $p$ and $q$ with respect to $dr\,du$, the total variation distance is $\lVert p-q\rVert_{\mathrm{TV}}=\tfrac12\int |p-q|\,dr\,du$, and the Kullback--Leibler divergence is $D_{\mathrm{KL}}(p\|q)=\int p\ln(p/q)\,dr\,du$.

A second bound uses the positive Ricci lower bound $\kappa=K/2$ on $(\mathbb{RP}^2,\bar{g})$. For the normalized volume measure $d\hat{V}_{\bar{g}}\equiv dV_{\bar{g}}/\mathrm{Vol}_{\bar{g}}(\mathbb{RP}^2)$, the Bakry--\'Emery curvature-dimension condition $\mathrm{CD}(K/2,\infty)$ gives Talagrand's $T_2$ inequality~\mbox{\cite{lott2009,Sturm2006}},
$W_{2,\bar{g}}^2(\mu,\hat{V}_{\bar{g}})\le (2/\kappa)D_{\mathrm{KL}}(\mu\,\|\,\hat{V}_{\bar{g}})$.
At the fixed point, $P_{\mathrm{RMT}}(x,y)\propto e^{2\Omega(x,y)}\sqrt{\det G(x,y)}$ identifies the pulled-back GOE measure with $\hat{V}_{\bar{g}}$. Taking $\mu=P_{\mathrm{WF}}$ and applying Eq.~\mbox{\eqref{eq:W2_conformal_comparison}} now bounds the squared transport distance directly by the relative entropy.
\begin{equation}
W_{2,g}^2(P_{\mathrm{WF}}, \tilde{P}_{\mathrm{RMT}}) \le \frac{4\, e^{-2\sigma_{\min}}}{K}\, D_{\mathrm{KL}}\!\left(P_{\mathrm{WF}} \,\|\, \tilde{P}_{\mathrm{RMT}}\right).
\label{eq:wasserstein_talagrand}
\end{equation}

When the pulled-back GOE measure equals the normalized volume measure, Eqs.~\mbox{\eqref{eq:wasserstein_explicit_pinsker}} and \mbox{\eqref{eq:wasserstein_talagrand}} bound the same squared Wasserstein distance in terms of the relative entropy $D_{\mathrm{KL}}(P_{\mathrm{WF}}\|\tilde{P}_{\mathrm{RMT}})$. Taking the smaller of the two bounds gives
\begin{equation}
\begin{aligned}
W_{2,g}^{2}(P_{\mathrm{WF}},\tilde{P}_{\mathrm{RMT}})
&\le C(\Lambda_{\mathrm{ETH}})\,\mathcal{F}(D_{\mathrm{KL}}),\\
\mathcal{F}(D_{\mathrm{KL}})
&\equiv \min\!\left\{\sqrt{\frac{D_{\mathrm{KL}}}{2}},\,
                      \frac{8}{\pi^2}D_{\mathrm{KL}}\right\}.
\end{aligned}
\label{eq:wasserstein_finite_bound}
\end{equation}
Here $C(\Lambda_{\mathrm{ETH}})=\pi^2e^{-2\sigma_{\min}}/(2K)$ is the geometric upper bound in Eq.~\mbox{\eqref{eq:eth_conjecture_section2}}. After factoring out this common scale, we denote the smaller of the two entropy-dependent factors by $\mathcal{F}(D_{\mathrm{KL}})$, which tends to zero with the relative entropy. The square-root term follows from Pinsker's inequality in Eq.~\mbox{\eqref{eq:wasserstein_explicit_pinsker}}, and the linear term follows from Talagrand's inequality in Eq.~\mbox{\eqref{eq:wasserstein_talagrand}}. As the system moves away from the chaotic fixed point toward the nearly integrable regime ($\Lambda<\Lambda_{\mathrm{ETH}}$), the strength of the bound in Eq.~\mbox{\eqref{eq:wasserstein_finite_bound}} depends on the ratio $e^{-2\sigma_{\min}}/K$. If $\sigma_{\min}\to-\infty$ and $K\to0^+$ together in this limit, $C(\Lambda_{\mathrm{ETH}})$ diverges and the bound loses its uniform prefactor. At a point where the mapping Jacobian loses rank, the pullback Fisher metric becomes degenerate and the Riemannian distance comparison in Eq.~\mbox{\eqref{eq:geodesic_conformal_comparison}} ceases to apply. Equation~\eqref{eq:wasserstein_finite_bound} expresses the geometric formulation of the ETH: the metric distance quantifies the deviation from GOE statistics induced by non-thermalizable low-energy quantum fluctuations, indicating that the proximity of a field theory to the random matrix ensemble is governed by the energy scale at which the chaotic attractor maintains structural rigidity.

\section{Discussion: Structural Breakdown in Nearly Integrable Regimes and Gauge-Field Extension}

The geometric framework established for non-integrable systems alters in nearly integrable regimes governed by the KAM theorem \cite{arnold2013mathematical}. In these regimes, the spectral mapping deviates from the shrinking gradient Ricci soliton configuration toward steady or expanding phases, categorized by the following structural variations:

\begin{enumerate}
    \item \textbf{Non-Equilibrium Vorticity:} In the presence of local conserved charges associated with integrable lines \cite{calabrese2016introduction}, the condition of vanishing functional vorticity is violated. The non-vanishing vorticity components modify the gradient-flow structure of Perelman's modified Ricci flow, indicating that the geometric deformation depends on non-scalar components.
    \item \textbf{Inhomogeneous Curvature:} Because the eigenvalue statistics follow mixed distributions known as Poisson-RMT hybrids \cite{berry1984semiclassical,BerryRobnik1984}, the spectral manifold is modeled here as a combination of flat tori ($R_{mn} = 0$) and curved regions. This composite topology lacks the uniform positivity $\mathrm{Ric} \ge \kappa > 0$ ($K > 0$) required for shrinking soliton rigidity, preventing the reduction to a single constant-curvature attractor.
    \item \textbf{Rank Deficiency of the Embedding:} In nearly integrable systems, parameter variations leave subsets of the energy spectrum invariant due to conservation laws \cite{mori2018thermalization}. Parameter displacements $V^a \neq 0$ can yield vanishing directional variations ($V^a J^i_{\ a} = 0$), inducing a rank deficiency in the Jacobian matrix such that $\mathrm{Rank}(J) < 2$. The pulled-back parameter metric becomes degenerate ($\det(g) = 0$), where the statistical distance is undefined. The Riemannian comparison in Eq.~\mbox{\eqref{eq:geodesic_conformal_comparison}} requires a nondegenerate Fisher metric. On approach to degeneracy, $\det\bar g=e^{4\sigma}\det g$ relates $\sigma$ to the ratio of the two metric determinants. The prefactor in Eq.~\mbox{\eqref{eq:wasserstein_finite_bound}} diverges if $e^{-2\sigma_{\min}}/K\to\infty$.
    \item \textbf{Soliton Bifurcation and Pre-thermalization:} With the loss of positive curvature bounds, the geometric deformation trajectories bifurcate. The soliton undergoes a geometric pinching mechanism, separating into distributed local expanding or flat solitons. This bifurcation suppresses thermalization, and the FRG trajectories track pre-thermalization regimes \cite{mori2018thermalization}.
\end{enumerate}

To incorporate non-vanishing vorticity within a covariant geometric framework while maintaining the ellipticity of the flow, an extension is formulated from the theory of generalized Bismut-Ricci flows on non-K\"{a}hler manifolds \cite{Oliynyk2006,StreetsTian2013,GarciaFernandezStreets2021}. In this framework, the non-gradient current deviates from the adiabatic Berry connection of the quantum state space. Instead, the antisymmetric configuration is governed by a Kalb-Ramond 2-form gauge field $B_{ab}$ \cite{KalbRamond1974} defined on the target manifold. The field strength of this background 2-form is the closed 3-form $H=dB$, which acts as a source of vorticity independent of state-space adiabatic potentials. The evolution equation is extended to the covariant low-energy effective flow in the Neveu--Schwarz--Neveu--Schwarz (NS--NS) sector on the bulk target manifold, with all indices and geometric quantities below referring to this bulk~\cite{Oliynyk2006,Tseytlin2007}:
\begin{equation}
\partial_{\tau} g_{ab} = -2 \left( R_{ab} + \nabla_a \nabla_b \psi_{\text{param}} \right) + \frac{1}{2} g^{cd} g^{ef} H_{ace} H_{bdf}.
\label{eq:ns_ns_flow_extended}
\end{equation}

Equation~\eqref{eq:ns_ns_flow_extended} shares a mathematical structure with the low-energy effective action in string theory, where the metric couples to the Kalb-Ramond 2-form field and the dilaton field \cite{Callan1985}. This relation is determined by the geometric structure of the target manifold. The 3-form torsion $H_{abc}$ is derived from the exterior derivative of the Kalb-Ramond gauge field, providing a geometric representation of non-gradient statistical currents from a bulk target manifold perspective.

Information-geometrically, Eq.~\eqref{eq:ns_ns_flow_extended} functions as a regularizer for the singular condition $\det(g) = 0$ under rank deficiency. In nearly integrable regimes, where the scalar potential component driving the Perelman-type gradient descent contracts due to Poisson level statistics, the target-manifold 3-form tensor $H_{abc}$ acts as a geometric constraint. This modification parameterizes the rank-deficient directions of the Jacobian matrix, preventing the parameter manifold from collapsing and defining the statistical distance along the remaining chaotic channels.

This generalized Ricci flow framework provides a covariant basis to evaluate entropy production rates \cite{KopferStreets2024}, mapping the non-gradient trajectories of the FRG across the mixed landscape. It accounts for the delay of the system in reaching the RMT fixed point, yielding a geometric measure to calculate pre-thermalization timescales \cite{mori2018thermalization}, while connecting bulk gravitational structures to quantum phase spaces.

\section{Summary}

This paper presents an information-geometric framework to analyze the mathematical foundations of the Eigenstate Thermalization Hypothesis (ETH) using the structural properties of information manifolds under geometric flows. The formulation connects the parameter dynamics of quantum field theories and spectral processes of random matrix ensembles through the following steps:

\begin{enumerate}
    \item \textbf{Ricci Flow Formulations:} Our framework relates the functional renormalization group (FRG) flow of coupling constants in the parameter space $\mathcal{M}_{\text{param}}(r,u)$ to the Fubini--Study geometry of the two-dimensional target state manifold $\mathcal{N}_{\text{state}}(x,y)$ of the gaussian orthogonal ensemble (GOE). On the parameter manifold, the Fisher metric evolves under Perelman's modified Ricci flow with scalar information potential $\psi_{\text{param}}$. On the eigenvalue manifold, the Dyson Fokker--Planck equation gives the initial probability current, from which we explicitly construct the corresponding potential $\Phi_0$ for gaussian confinement and power-law level repulsion [Eq.~\eqref{eq:spec_initial_potential}]. At a spectral fixed point ($\partial_t G_{ij}=0$) satisfying the matching condition~\eqref{eq:spec_cancellation_criterion}, Perelman's metric equation~\eqref{eq:perelman_flow_metric} takes the spectral form $\mathcal R_{ij}+\nabla_i\nabla_j\Phi_0=0$. Taking its trace gives $\mathcal R[G]+\Delta_G\Phi_0=0$ [Eq.~\eqref{eq:spec_fixed_point_trace}], so the spectral counterpart of Perelman's scalar equation~\eqref{eq:perelman_flow_dilaton} requires $\left.\partial_t\Phi\right|_{t=0}=0$. Thus, the potential obtained explicitly from the Dyson current in Eq.~\eqref{eq:spec_initial_potential} satisfies the stationary spectral forms of both coupled Perelman equations~\eqref{eq:perelman_flow_metric} and~\eqref{eq:perelman_flow_dilaton}.
    \item \textbf{Pullback Mapping and Monge-Amp\`{e}re Structure:} Evaluating the coordinate Jacobian matrix under conformal Weyl scaling and the curvature equalization condition $\bar{R}_g = \bar{R}_G \equiv K$ embeds the field-theoretic parameter space into the state space. This mapping yields a pullback matching relation $g_{ab} = J^i_{\ a} J^j_{\ b} G_{ij}(x, y)$ belonging to the generalized Monge-Amp\`{e}re class. At the infrared fixed points, this differential system reduces to a matching of the invariant Riemannian volume elements under a conformal map, with the coordinate mapping given by Eqs.~\eqref{eq:explicit_x_solution} and \eqref{eq:explicit_y_solution}.
    \item \textbf{Scale-Dependent Crossover and Wasserstein Bound:} This geometric alignment depends on the energy scale. While high-energy sectors follow RMT universality, low-energy collective modes near the Wilson-Fisher fixed point exhibit a crossover to a Poisson spectral distribution. Evaluating the optimal transport cost on the uniformized fixed-point geometry $(\mathbb{RP}^2, \bar{g}_{ab} = e^{2\sigma}g_{ab})$ via bi-Lipschitz distance comparison, Pinsker's inequality, and Talagrand's $T_2$ transport-entropy bound links the chaotic energy scale $\Lambda_{\text{ETH}}$ to a finite upper bound on the squared second Wasserstein distance:
    \begin{equation}
    \begin{aligned}
    \Lambda \geq \Lambda_{\text{ETH}} \iff {}& W_{2,g}^2(P_{\text{WF}}, \tilde{P}_{\text{RMT}}) \\
    &{}\le C(\Lambda_{\mathrm{ETH}})\,\mathcal{F}(D_{\mathrm{KL}}),
    \end{aligned}
    \label{eq:summary_wasserstein_bound}
    \end{equation}
    where $C(\Lambda_{\mathrm{ETH}})$ is the fixed-point geometric prefactor and $\mathcal{F}(D_{\mathrm{KL}})$ is the minimum in \mbox{Eq.~\eqref{eq:wasserstein_finite_bound}}. At fixed geometry, the scale dependence of the bound enters through the relative entropy of the two distributions. As the system approaches the nearly integrable regime, the prefactor diverges if $e^{-2\sigma_{\min}}/K\to\infty$. If the mapping Jacobian loses rank, the pullback metric becomes degenerate and the fixed-point distance comparison ceases to apply.
    \item \textbf{Soliton Rigidity and RMT Convergence:} Under Perelman's uniqueness and rigidity theorems for shrinking gradient Ricci solitons on closed manifolds, the metric flow at energy scales $\Lambda \geq \Lambda_{\text{ETH}}$ is constrained to a configuration with a positive lower-bounded Ricci curvature ($\mathrm{Ric} \ge \kappa > 0$). This constraint, together with the finite Wasserstein bound, drives the coordinate mappings to converge to the invariant measure of the orthogonal random matrix ensemble satisfying the $P(G_{ij}) \sim \lvert G \rvert^{-2}$ distribution, providing the geometric conditions for many-body thermalization.
\end{enumerate}

\begin{acknowledgments}
K.-S. K. was supported by the National Research Foundation of Korea (NRF) grant funded by the Ministry of Education, Science, and Technology (Grant No. RS-2024-00337134). J.~M.~B. acknowledges support from the NRF (Grant No.~RS2022-NR072365). Technical assistance, structural proofreading, and algebraic verification during the manuscript preparation were provided by an artificial intelligence language model collaborator, in accordance with the editorial policies of the American Physical Society.
\end{acknowledgments}

\end{document}